\documentclass[aps,prl,twocolumn,10pt,preprintnumbers,tightenlines,nofootinbib,superscriptaddress]{revtex4-2}
\usepackage{amsmath,amssymb,graphicx,booktabs}
\graphicspath{{figures/}}
\usepackage[colorlinks=true,breaklinks=true]{hyperref}
\hypersetup{allcolors=blue}
\usepackage{orcidlink}
\usepackage{capt-of}
\usepackage{xspace}

\newcommand{\lcdm}{\ensuremath{\Lambda\mathrm{CDM}}\xspace}
\newcommand{\originalDataset}[1]{\ensuremath{\dataset{#1}^{\mathrm{orig}}}}
\def\MPl{M_{\rm Pl}}

\definecolor{TYviolet}{rgb}{0.47,0.10,0.65}

\newcommand{\dmDilution}{\ensuremath{a^{-3}}} 
\newcommand{\dataset}[1]{\ensuremath{\mathcal{D}_{#1}}}
\newcommand{\lrfMassless}{\ensuremath{\mathrm{LRF}_0}}
\newcommand{\uncoupledQuintessence}{UFS}
\newcommand{\omegaSpectator}{\ensuremath{10^{-5}}} 
\newcommand{\lightPosteriorMassMax}{\ensuremath{3.5}} 
\newcommand{\posteriorInnerLevel}{68\%} 
\newcommand{\posteriorOuterLevel}{95\%} 

\newcommand{\fitMasslessMass}{\ensuremath{0}} 
\newcommand{\fitUncoupledBetaScaled}{\ensuremath{0}} 

\newcommand{\postDoneLightTheta}{\ensuremath{1.04184\pm0.00028}} 
\newcommand{\postDoneLightBaryon}{\ensuremath{0.02231\pm0.00014}} 
\newcommand{\postDoneLightLogA}{\ensuremath{3.045\pm0.014}} 
\newcommand{\postDoneLightTilt}{\ensuremath{0.9639^{+0.0038}_{-0.0037}}} 
\newcommand{\postDoneLightTau}{\ensuremath{0.0544^{+0.0069}_{-0.0070}}} 
\newcommand{\postDoneLightBetaScaled}{\ensuremath{2.5\pm1.2}} 
\newcommand{\postDoneLightMass}{\ensuremath{1.02^{+0.62}_{-0.70}}} 
\newcommand{\postDoneLightHubble}{\ensuremath{68.04\pm0.51}} 
\newcommand{\HzerobfDthreeLMassless}{\ensuremath{68.79}} 
\newcommand{\dchiDfiveLLight}{\ensuremath{-16.34}} 
\newcommand{\dchiDfiveLWowa}{\ensuremath{-18.98}} 
\newcommand{\dchiDfiveRLight}{\ensuremath{-10.31}} 
\newcommand{\dchiDfiveRLightWowa}{\ensuremath{+1.46}} 
\newcommand{\dchiDfiveRWowa}{\ensuremath{-11.77}} 
\newcommand{\dchiDfourLLight}{\ensuremath{-11.12}} 
\newcommand{\dchiDfourLWowa}{\ensuremath{-14.44}} 
\newcommand{\dchiDfourRLight}{\ensuremath{-8.48}} 
\newcommand{\dchiDfourRLightWowa}{\ensuremath{+2.49}} 
\newcommand{\dchiDfourRWowa}{\ensuremath{-10.97}} 
\newcommand{\fitDoneCalLCDMChi}{\ensuremath{4199.1}} 
\newcommand{\fitDoneCalLightChi}{\ensuremath{4198.7}} 
\newcommand{\fitDoneCalWowaChi}{\ensuremath{4195.6}} 
\newcommand{\fitDoneCalMasslessChi}{\ensuremath{4198.7}} 
\newcommand{\fitDoneCalUncoupledChi}{\ensuremath{4199.2}} 
\newcommand{\dchiDoneCalLight}{\ensuremath{-0.40}} 
\newcommand{\dchiDoneCalWowa}{\ensuremath{-3.51}} 
\newcommand{\dchiDoneCalMassless}{\ensuremath{-0.40}} 
\newcommand{\dchiDoneCalUncoupled}{\ensuremath{+0.02}} 
\newcommand{\dchiDthreeLLight}{\ensuremath{-8.73}} 
\newcommand{\dchiDthreeLMassless}{\ensuremath{-2.41}} 
\newcommand{\dchiDthreeLMasslessLight}{\ensuremath{+6.32}} 
\newcommand{\dchiDthreeLMasslessLightBao}{\ensuremath{+2.19}} 
\newcommand{\dchiDthreeLMasslessLightSn}{\ensuremath{+4.24}} 
\newcommand{\dchiDthreeLUncoupled}{\ensuremath{-1.24}} 
\newcommand{\dchiDthreeLWowa}{\ensuremath{-8.79}} 
\newcommand{\dchiDtwoSLight}{\ensuremath{-5.53}} 
\newcommand{\dchiDtwoSWowa}{\ensuremath{-8.67}} 
\newcommand{\fitDfiveLLCDMBaryon}{\ensuremath{0.02252}} 
\newcommand{\fitDfiveLLCDMChi}{\ensuremath{2440.9}} 
\newcommand{\fitDfiveLLCDMChiAct}{\ensuremath{121.7}} 
\newcommand{\fitDfiveLLCDMChiActLens}{\ensuremath{13.9}} 
\newcommand{\fitDfiveLLCDMChiBao}{\ensuremath{13.5}} 
\newcommand{\fitDfiveLLCDMChiLowEE}{\ensuremath{391.3}} 
\newcommand{\fitDfiveLLCDMChiLowTT}{\ensuremath{21.9}} 
\newcommand{\fitDfiveLLCDMChiPlanckCut}{\ensuremath{220.9}} 
\newcommand{\fitDfiveLLCDMChiPlanckLens}{\ensuremath{8.3}} 
\newcommand{\fitDfiveLLCDMChiSn}{\ensuremath{1649.1}} 
\newcommand{\fitDfiveLLCDMDarkMatter}{\ensuremath{0.11765}} 
\newcommand{\fitDfiveLLCDMHubble}{\ensuremath{68.16}} 
\newcommand{\fitDfiveLLCDMLogA}{\ensuremath{3.0589}} 
\newcommand{\fitDfiveLLCDMSeightComb}{\ensuremath{0.8158}} 
\newcommand{\fitDfiveLLCDMSigmaEightComb}{\ensuremath{0.8117}} 
\newcommand{\fitDfiveLLCDMTau}{\ensuremath{0.0633}} 
\newcommand{\fitDfiveLLCDMTheta}{\ensuremath{1.04180}} 
\newcommand{\fitDfiveLLCDMTilt}{\ensuremath{0.9745}} 
\newcommand{\fitDfiveLLightBaryon}{\ensuremath{0.02247}} 
\newcommand{\fitDfiveLLightBetaScaled}{\ensuremath{4.54}} 
\newcommand{\fitDfiveLLightChi}{\ensuremath{2424.6}} 
\newcommand{\fitDfiveLLightChiAct}{\ensuremath{120.8}} 
\newcommand{\fitDfiveLLightChiActLens}{\ensuremath{14.0}} 
\newcommand{\fitDfiveLLightChiBao}{\ensuremath{8.7}} 
\newcommand{\fitDfiveLLightChiLowEE}{\ensuremath{390.2}} 
\newcommand{\fitDfiveLLightChiLowTT}{\ensuremath{22.5}} 
\newcommand{\fitDfiveLLightChiPlanckCut}{\ensuremath{221.2}} 
\newcommand{\fitDfiveLLightChiPlanckLens}{\ensuremath{8.5}} 
\newcommand{\fitDfiveLLightChiSn}{\ensuremath{1638.5}} 
\newcommand{\fitDfiveLLightHubble}{\ensuremath{67.11}} 
\newcommand{\fitDfiveLLightLogA}{\ensuremath{3.0518}} 
\newcommand{\fitDfiveLLightMass}{\ensuremath{2.34}} 
\newcommand{\fitDfiveLLightSeightComb}{\ensuremath{0.8282}} 
\newcommand{\fitDfiveLLightSigmaEightComb}{\ensuremath{0.8110}} 
\newcommand{\fitDfiveLLightTau}{\ensuremath{0.0587}} 
\newcommand{\fitDfiveLLightTheta}{\ensuremath{1.04165}} 
\newcommand{\fitDfiveLLightTilt}{\ensuremath{0.9724}} 
\newcommand{\fitDfiveLWowaBaryon}{\ensuremath{0.02250}} 
\newcommand{\fitDfiveLWowaChi}{\ensuremath{2421.9}} 
\newcommand{\fitDfiveLWowaChiAct}{\ensuremath{119.8}} 
\newcommand{\fitDfiveLWowaChiActLens}{\ensuremath{13.7}} 
\newcommand{\fitDfiveLWowaChiBao}{\ensuremath{8.7}} 
\newcommand{\fitDfiveLWowaChiLowEE}{\ensuremath{390.4}} 
\newcommand{\fitDfiveLWowaChiLowTT}{\ensuremath{22.1}} 
\newcommand{\fitDfiveLWowaChiPlanckCut}{\ensuremath{220.9}} 
\newcommand{\fitDfiveLWowaChiPlanckLens}{\ensuremath{8.7}} 
\newcommand{\fitDfiveLWowaChiSn}{\ensuremath{1637.5}} 
\newcommand{\fitDfiveLWowaDarkMatter}{\ensuremath{0.11849}} 
\newcommand{\fitDfiveLWowaHubble}{\ensuremath{66.86}} 
\newcommand{\fitDfiveLWowaLogA}{\ensuremath{3.0532}} 
\newcommand{\fitDfiveLWowaSeightComb}{\ensuremath{0.8294}} 
\newcommand{\fitDfiveLWowaSigmaEightComb}{\ensuremath{0.8071}} 
\newcommand{\fitDfiveLWowaTau}{\ensuremath{0.0597}} 
\newcommand{\fitDfiveLWowaTheta}{\ensuremath{1.04173}} 
\newcommand{\fitDfiveLWowaTilt}{\ensuremath{0.9725}} 
\newcommand{\fitDfiveLWowaWa}{\ensuremath{-0.769}} 
\newcommand{\fitDfiveLWowaWzero}{\ensuremath{-0.766}} 
\newcommand{\fitDfourLLCDMBaryon}{\ensuremath{0.02254}} 
\newcommand{\fitDfourLLCDMChi}{\ensuremath{819.8}} 
\newcommand{\fitDfourLLCDMChiAct}{\ensuremath{122.1}} 
\newcommand{\fitDfourLLCDMChiActLens}{\ensuremath{13.9}} 
\newcommand{\fitDfourLLCDMChiBao}{\ensuremath{12.5}} 
\newcommand{\fitDfourLLCDMChiLowEE}{\ensuremath{391.1}} 
\newcommand{\fitDfourLLCDMChiLowTT}{\ensuremath{21.8}} 
\newcommand{\fitDfourLLCDMChiPlanckCut}{\ensuremath{221.0}} 
\newcommand{\fitDfourLLCDMChiPlanckLens}{\ensuremath{8.3}} 
\newcommand{\fitDfourLLCDMChiSn}{\ensuremath{28.4}} 
\newcommand{\fitDfourLLCDMDarkMatter}{\ensuremath{0.11739}} 
\newcommand{\fitDfourLLCDMHubble}{\ensuremath{68.27}} 
\newcommand{\fitDfourLLCDMLogA}{\ensuremath{3.0597}} 
\newcommand{\fitDfourLLCDMSeightComb}{\ensuremath{0.8132}} 
\newcommand{\fitDfourLLCDMSigmaEightComb}{\ensuremath{0.8110}} 
\newcommand{\fitDfourLLCDMTau}{\ensuremath{0.0629}} 
\newcommand{\fitDfourLLCDMTheta}{\ensuremath{1.04178}} 
\newcommand{\fitDfourLLCDMTilt}{\ensuremath{0.9747}} 
\newcommand{\fitDfourLLightBaryon}{\ensuremath{0.02245}} 
\newcommand{\fitDfourLLightBetaScaled}{\ensuremath{5.29}} 
\newcommand{\fitDfourLLightChi}{\ensuremath{808.6}} 
\newcommand{\fitDfourLLightChiAct}{\ensuremath{120.1}} 
\newcommand{\fitDfourLLightChiActLens}{\ensuremath{13.9}} 
\newcommand{\fitDfourLLightChiBao}{\ensuremath{8.7}} 
\newcommand{\fitDfourLLightChiLowEE}{\ensuremath{390.5}} 
\newcommand{\fitDfourLLightChiLowTT}{\ensuremath{22.8}} 
\newcommand{\fitDfourLLightChiPlanckCut}{\ensuremath{221.5}} 
\newcommand{\fitDfourLLightChiPlanckLens}{\ensuremath{8.8}} 
\newcommand{\fitDfourLLightChiSn}{\ensuremath{22.3}} 
\newcommand{\fitDfourLLightHubble}{\ensuremath{66.86}} 
\newcommand{\fitDfourLLightLogA}{\ensuremath{3.0555}} 
\newcommand{\fitDfourLLightMass}{\ensuremath{2.35}} 
\newcommand{\fitDfourLLightSeightComb}{\ensuremath{0.8346}} 
\newcommand{\fitDfourLLightSigmaEightComb}{\ensuremath{0.8136}} 
\newcommand{\fitDfourLLightTau}{\ensuremath{0.0598}} 
\newcommand{\fitDfourLLightTheta}{\ensuremath{1.04165}} 
\newcommand{\fitDfourLLightTilt}{\ensuremath{0.9718}} 
\newcommand{\fitDfourLWowaBaryon}{\ensuremath{0.02251}} 
\newcommand{\fitDfourLWowaChi}{\ensuremath{805.3}} 
\newcommand{\fitDfourLWowaChiAct}{\ensuremath{119.9}} 
\newcommand{\fitDfourLWowaChiActLens}{\ensuremath{13.7}} 
\newcommand{\fitDfourLWowaChiBao}{\ensuremath{7.8}} 
\newcommand{\fitDfourLWowaChiLowEE}{\ensuremath{390.8}} 
\newcommand{\fitDfourLWowaChiLowTT}{\ensuremath{22.1}} 
\newcommand{\fitDfourLWowaChiPlanckCut}{\ensuremath{221.0}} 
\newcommand{\fitDfourLWowaChiPlanckLens}{\ensuremath{8.6}} 
\newcommand{\fitDfourLWowaChiSn}{\ensuremath{21.4}} 
\newcommand{\fitDfourLWowaDarkMatter}{\ensuremath{0.11832}} 
\newcommand{\fitDfourLWowaHubble}{\ensuremath{66.24}} 
\newcommand{\fitDfourLWowaLogA}{\ensuremath{3.0551}} 
\newcommand{\fitDfourLWowaSeightComb}{\ensuremath{0.8307}} 
\newcommand{\fitDfourLWowaSigmaEightComb}{\ensuremath{0.8012}} 
\newcommand{\fitDfourLWowaTau}{\ensuremath{0.0617}} 
\newcommand{\fitDfourLWowaTheta}{\ensuremath{1.04173}} 
\newcommand{\fitDfourLWowaTilt}{\ensuremath{0.9730}} 
\newcommand{\fitDfourLWowaWa}{\ensuremath{-0.845}} 
\newcommand{\fitDfourLWowaWzero}{\ensuremath{-0.722}} 
\newcommand{\fitDthreeLLCDMBaryon}{\ensuremath{0.02255}} 
\newcommand{\fitDthreeLLCDMChi}{\ensuremath{2197.1}} 
\newcommand{\fitDthreeLLCDMChiAct}{\ensuremath{122.1}} 
\newcommand{\fitDthreeLLCDMChiActLens}{\ensuremath{13.9}} 
\newcommand{\fitDthreeLLCDMChiBao}{\ensuremath{12.4}} 
\newcommand{\fitDthreeLLCDMChiLowEE}{\ensuremath{391.1}} 
\newcommand{\fitDthreeLLCDMChiLowTT}{\ensuremath{21.8}} 
\newcommand{\fitDthreeLLCDMChiPlanckCut}{\ensuremath{221.0}} 
\newcommand{\fitDthreeLLCDMChiPlanckLens}{\ensuremath{8.3}} 
\newcommand{\fitDthreeLLCDMChiSn}{\ensuremath{1405.7}} 
\newcommand{\fitDthreeLLCDMDarkMatter}{\ensuremath{0.11739}} 
\newcommand{\fitDthreeLLCDMHubble}{\ensuremath{68.28}} 
\newcommand{\fitDthreeLLCDMLogA}{\ensuremath{3.0598}} 
\newcommand{\fitDthreeLLCDMSeightComb}{\ensuremath{0.8132}} 
\newcommand{\fitDthreeLLCDMSigmaEightComb}{\ensuremath{0.8111}} 
\newcommand{\fitDthreeLLCDMTau}{\ensuremath{0.0629}} 
\newcommand{\fitDthreeLLCDMTheta}{\ensuremath{1.04179}} 
\newcommand{\fitDthreeLLCDMTilt}{\ensuremath{0.9748}} 
\newcommand{\fitDthreeLLightBaryon}{\ensuremath{0.02247}} 
\newcommand{\fitDthreeLLightBetaScaled}{\ensuremath{4.10}} 
\newcommand{\fitDthreeLLightChi}{\ensuremath{2188.4}} 
\newcommand{\fitDthreeLLightChiAct}{\ensuremath{120.6}} 
\newcommand{\fitDthreeLLightChiActLens}{\ensuremath{13.9}} 
\newcommand{\fitDthreeLLightChiBao}{\ensuremath{8.7}} 
\newcommand{\fitDthreeLLightChiLowEE}{\ensuremath{390.4}} 
\newcommand{\fitDthreeLLightChiLowTT}{\ensuremath{22.5}} 
\newcommand{\fitDthreeLLightChiPlanckCut}{\ensuremath{221.1}} 
\newcommand{\fitDthreeLLightChiPlanckLens}{\ensuremath{8.6}} 
\newcommand{\fitDthreeLLightChiSn}{\ensuremath{1402.5}} 
\newcommand{\fitDthreeLLightHubble}{\ensuremath{67.72}} 
\newcommand{\fitDthreeLLightLogA}{\ensuremath{3.0540}} 
\newcommand{\fitDthreeLLightMass}{\ensuremath{2.13}} 
\newcommand{\fitDthreeLLightSeightComb}{\ensuremath{0.8266}} 
\newcommand{\fitDthreeLLightSigmaEightComb}{\ensuremath{0.8171}} 
\newcommand{\fitDthreeLLightTau}{\ensuremath{0.0597}} 
\newcommand{\fitDthreeLLightTheta}{\ensuremath{1.04165}} 
\newcommand{\fitDthreeLLightTilt}{\ensuremath{0.9723}} 
\newcommand{\fitDthreeLMasslessBaryon}{\ensuremath{0.02246}} 
\newcommand{\fitDthreeLMasslessBetaScaled}{\ensuremath{2.66}} 
\newcommand{\fitDthreeLMasslessChi}{\ensuremath{2194.7}} 
\newcommand{\fitDthreeLMasslessChiAct}{\ensuremath{120.7}} 
\newcommand{\fitDthreeLMasslessChiActLens}{\ensuremath{13.9}} 
\newcommand{\fitDthreeLMasslessChiBao}{\ensuremath{10.9}} 
\newcommand{\fitDthreeLMasslessChiLowEE}{\ensuremath{390.3}} 
\newcommand{\fitDthreeLMasslessChiLowTT}{\ensuremath{22.5}} 
\newcommand{\fitDthreeLMasslessChiPlanckCut}{\ensuremath{221.0}} 
\newcommand{\fitDthreeLMasslessChiPlanckLens}{\ensuremath{8.6}} 
\newcommand{\fitDthreeLMasslessChiSn}{\ensuremath{1406.8}} 
\newcommand{\fitDthreeLMasslessLogA}{\ensuremath{3.0532}} 
\newcommand{\fitDthreeLMasslessSeightComb}{\ensuremath{0.8206}} 
\newcommand{\fitDthreeLMasslessSigmaEightComb}{\ensuremath{0.8257}} 
\newcommand{\fitDthreeLMasslessTau}{\ensuremath{0.0595}} 
\newcommand{\fitDthreeLMasslessTheta}{\ensuremath{1.04169}} 
\newcommand{\fitDthreeLMasslessTilt}{\ensuremath{0.9722}} 
\newcommand{\fitDthreeLUncoupledBaryon}{\ensuremath{0.02253}} 
\newcommand{\fitDthreeLUncoupledDarkMatter}{\ensuremath{0.11733}} 
\newcommand{\fitDthreeLUncoupledHubble}{\ensuremath{67.61}} 
\newcommand{\fitDthreeLUncoupledLogA}{\ensuremath{3.0606}} 
\newcommand{\fitDthreeLUncoupledMass}{\ensuremath{2.00}} 
\newcommand{\fitDthreeLUncoupledPhiIni}{\ensuremath{0.34}} 
\newcommand{\fitDthreeLUncoupledSeight}{\ensuremath{0.8150}} 
\newcommand{\fitDthreeLUncoupledSigmaEight}{\ensuremath{0.8052}} 
\newcommand{\fitDthreeLUncoupledTau}{\ensuremath{0.0637}} 
\newcommand{\fitDthreeLUncoupledTheta}{\ensuremath{1.04180}} 
\newcommand{\fitDthreeLUncoupledTilt}{\ensuremath{0.9752}} 
\newcommand{\fitDthreeLWowaBaryon}{\ensuremath{0.02251}} 
\newcommand{\fitDthreeLWowaChi}{\ensuremath{2188.3}} 
\newcommand{\fitDthreeLWowaChiAct}{\ensuremath{120.4}} 
\newcommand{\fitDthreeLWowaChiActLens}{\ensuremath{13.7}} 
\newcommand{\fitDthreeLWowaChiBao}{\ensuremath{9.5}} 
\newcommand{\fitDthreeLWowaChiLowEE}{\ensuremath{390.4}} 
\newcommand{\fitDthreeLWowaChiLowTT}{\ensuremath{22.1}} 
\newcommand{\fitDthreeLWowaChiPlanckCut}{\ensuremath{220.8}} 
\newcommand{\fitDthreeLWowaChiPlanckLens}{\ensuremath{8.5}} 
\newcommand{\fitDthreeLWowaChiSn}{\ensuremath{1402.9}} 
\newcommand{\fitDthreeLWowaDarkMatter}{\ensuremath{0.11828}} 
\newcommand{\fitDthreeLWowaHubble}{\ensuremath{67.58}} 
\newcommand{\fitDthreeLWowaLogA}{\ensuremath{3.0526}} 
\newcommand{\fitDthreeLWowaSeightComb}{\ensuremath{0.8237}} 
\newcommand{\fitDthreeLWowaSigmaEightComb}{\ensuremath{0.8108}} 
\newcommand{\fitDthreeLWowaTau}{\ensuremath{0.0600}} 
\newcommand{\fitDthreeLWowaTheta}{\ensuremath{1.04174}} 
\newcommand{\fitDthreeLWowaTilt}{\ensuremath{0.9728}} 
\newcommand{\fitDthreeLWowaWa}{\ensuremath{-0.508}} 
\newcommand{\fitDthreeLWowaWzero}{\ensuremath{-0.855}} 
\newcommand{\fitDtwoSLCDMChi}{\ensuremath{768.9}} 
\newcommand{\fitDtwoSLCDMChiAct}{\ensuremath{122.7}} 
\newcommand{\fitDtwoSLCDMChiBao}{\ensuremath{11.8}} 
\newcommand{\fitDtwoSLCDMChiLowEE}{\ensuremath{390.8}} 
\newcommand{\fitDtwoSLCDMChiLowTT}{\ensuremath{21.7}} 
\newcommand{\fitDtwoSLCDMChiPlanckCut}{\ensuremath{221.5}} 
\newcommand{\fitDtwoSLightChi}{\ensuremath{763.3}} 
\newcommand{\fitDtwoSLightChiAct}{\ensuremath{120.2}} 
\newcommand{\fitDtwoSLightChiBao}{\ensuremath{8.6}} 
\newcommand{\fitDtwoSLightChiLowEE}{\ensuremath{390.2}} 
\newcommand{\fitDtwoSLightChiLowTT}{\ensuremath{22.7}} 
\newcommand{\fitDtwoSLightChiPlanckCut}{\ensuremath{221.5}} 
\newcommand{\fitDtwoSWowaChi}{\ensuremath{760.2}} 
\newcommand{\fitDtwoSWowaChiAct}{\ensuremath{119.0}} 
\newcommand{\fitDtwoSWowaChiBao}{\ensuremath{7.1}} 
\newcommand{\fitDtwoSWowaChiLowEE}{\ensuremath{390.3}} 
\newcommand{\fitDtwoSWowaChiLowTT}{\ensuremath{22.4}} 
\newcommand{\fitDtwoSWowaChiPlanckCut}{\ensuremath{221.2}} 
\newcommand{\postDoneLightDarkMatterTodayComb}{\ensuremath{0.11881^{+0.00089}_{-0.00090}}} 
\newcommand{\postDoneLightSeightComb}{\ensuremath{0.8316\pm0.0102}} 
\newcommand{\postDoneLightSigmaEightComb}{\ensuremath{0.8230^{+0.0092}_{-0.0090}}} 
\newcommand{\postDthreeLLightBaryon}{\ensuremath{0.02247\pm0.00011}} 
\newcommand{\postDthreeLLightBetaScaled}{\ensuremath{3.7\pm1.5}} 
\newcommand{\postDthreeLLightDarkMatterTodayComb}{\ensuremath{0.11756\pm0.00063}} 
\newcommand{\postDthreeLLightHubble}{\ensuremath{67.87^{+0.65}_{-0.63}}} 
\newcommand{\postDthreeLLightLogA}{\ensuremath{3.056\pm0.011}} 
\newcommand{\postDthreeLLightMass}{\ensuremath{2.04^{+0.41}_{-0.35}}} 
\newcommand{\postDthreeLLightSeightComb}{\ensuremath{0.8253\pm0.0082}} 
\newcommand{\postDthreeLLightSigmaEightComb}{\ensuremath{0.8179^{+0.0093}_{-0.0094}}} 
\newcommand{\postDthreeLLightTau}{\ensuremath{0.0606\pm0.0058}} 
\newcommand{\postDthreeLLightTheta}{\ensuremath{1.04167\pm0.00025}} 
\newcommand{\postDthreeLLightTilt}{\ensuremath{0.9727\pm0.0038}} 
\newcommand{\postDtwoSLightBaryon}{\ensuremath{0.02246\pm0.00011}} 
\newcommand{\postDtwoSLightBetaScaled}{\ensuremath{4.2^{+1.7}_{-1.8}}} 
\newcommand{\postDtwoSLightDarkMatterTodayComb}{\ensuremath{0.11753^{+0.00078}_{-0.00079}}} 
\newcommand{\postDtwoSLightHubble}{\ensuremath{68.0\pm1.1}} 
\newcommand{\postDtwoSLightLogA}{\ensuremath{3.057\pm0.013}} 
\newcommand{\postDtwoSLightMass}{\ensuremath{1.72^{+0.72}_{-0.93}}} 
\newcommand{\postDtwoSLightSeightComb}{\ensuremath{0.8281\pm0.0122}} 
\newcommand{\postDtwoSLightSigmaEightComb}{\ensuremath{0.8224\pm0.0138}} 
\newcommand{\postDtwoSLightTau}{\ensuremath{0.0608\pm0.0062}} 
\newcommand{\postDtwoSLightTheta}{\ensuremath{1.04166\pm0.00025}} 
\newcommand{\postDtwoSLightTilt}{\ensuremath{0.9723\pm0.0038}} 
\newcommand{\rangeDthreeLGpc}{\ensuremath{2.1}} 
\newcommand{\zPhantomEndDthreeLLight}{\ensuremath{0.88}} 
\newcommand{\zTurnDthreeLLight}{\ensuremath{1.73}} 

\newcommand{\fitDfiveRLCDMBaryon}{\ensuremath{0.02254}} 
\newcommand{\fitDfiveRLCDMChi}{\ensuremath{2426.5}} 
\newcommand{\fitDfiveRLCDMChiAct}{\ensuremath{122.1}} 
\newcommand{\fitDfiveRLCDMChiActLens}{\ensuremath{13.9}} 
\newcommand{\fitDfiveRLCDMChiBao}{\ensuremath{12.5}} 
\newcommand{\fitDfiveRLCDMChiLowEE}{\ensuremath{391.1}} 
\newcommand{\fitDfiveRLCDMChiLowTT}{\ensuremath{21.8}} 
\newcommand{\fitDfiveRLCDMChiPlanckCut}{\ensuremath{221.0}} 
\newcommand{\fitDfiveRLCDMChiPlanckLens}{\ensuremath{8.3}} 
\newcommand{\fitDfiveRLCDMChiSn}{\ensuremath{1635.1}} 
\newcommand{\fitDfiveRLCDMDarkMatter}{\ensuremath{0.11739}} 
\newcommand{\fitDfiveRLCDMHubble}{\ensuremath{68.27}} 
\newcommand{\fitDfiveRLCDMLogA}{\ensuremath{3.0597}} 
\newcommand{\fitDfiveRLCDMSeightComb}{\ensuremath{0.8132}} 
\newcommand{\fitDfiveRLCDMSigmaEightComb}{\ensuremath{0.8110}} 
\newcommand{\fitDfiveRLCDMTau}{\ensuremath{0.0629}} 
\newcommand{\fitDfiveRLCDMTheta}{\ensuremath{1.04179}} 
\newcommand{\fitDfiveRLCDMTilt}{\ensuremath{0.9747}} 
\newcommand{\fitDfiveRLightBaryon}{\ensuremath{0.02247}} 
\newcommand{\fitDfiveRLightBetaScaled}{\ensuremath{4.01}} 
\newcommand{\fitDfiveRLightChi}{\ensuremath{2416.2}} 
\newcommand{\fitDfiveRLightChiAct}{\ensuremath{120.6}} 
\newcommand{\fitDfiveRLightChiActLens}{\ensuremath{13.9}} 
\newcommand{\fitDfiveRLightChiBao}{\ensuremath{8.7}} 
\newcommand{\fitDfiveRLightChiLowEE}{\ensuremath{390.2}} 
\newcommand{\fitDfiveRLightChiLowTT}{\ensuremath{22.5}} 
\newcommand{\fitDfiveRLightChiPlanckCut}{\ensuremath{221.3}} 
\newcommand{\fitDfiveRLightChiPlanckLens}{\ensuremath{8.5}} 
\newcommand{\fitDfiveRLightChiSn}{\ensuremath{1630.3}} 
\newcommand{\fitDfiveRLightHubble}{\ensuremath{67.67}} 
\newcommand{\fitDfiveRLightLogA}{\ensuremath{3.0518}} 
\newcommand{\fitDfiveRLightMass}{\ensuremath{2.15}} 
\newcommand{\fitDfiveRLightSeightComb}{\ensuremath{0.8260}} 
\newcommand{\fitDfiveRLightSigmaEightComb}{\ensuremath{0.8158}} 
\newcommand{\fitDfiveRLightTau}{\ensuremath{0.0587}} 
\newcommand{\fitDfiveRLightTheta}{\ensuremath{1.04169}} 
\newcommand{\fitDfiveRLightTilt}{\ensuremath{0.9725}} 
\newcommand{\fitDfiveRWowaBaryon}{\ensuremath{0.02252}} 
\newcommand{\fitDfiveRWowaChi}{\ensuremath{2414.7}} 
\newcommand{\fitDfiveRWowaChiAct}{\ensuremath{120.4}} 
\newcommand{\fitDfiveRWowaChiActLens}{\ensuremath{13.8}} 
\newcommand{\fitDfiveRWowaChiBao}{\ensuremath{9.3}} 
\newcommand{\fitDfiveRWowaChiLowEE}{\ensuremath{390.4}} 
\newcommand{\fitDfiveRWowaChiLowTT}{\ensuremath{22.0}} 
\newcommand{\fitDfiveRWowaChiPlanckCut}{\ensuremath{221.0}} 
\newcommand{\fitDfiveRWowaChiPlanckLens}{\ensuremath{8.4}} 
\newcommand{\fitDfiveRWowaChiSn}{\ensuremath{1629.4}} 
\newcommand{\fitDfiveRWowaDarkMatter}{\ensuremath{0.11825}} 
\newcommand{\fitDfiveRWowaHubble}{\ensuremath{67.49}} 
\newcommand{\fitDfiveRWowaLogA}{\ensuremath{3.0511}} 
\newcommand{\fitDfiveRWowaSeightComb}{\ensuremath{0.8233}} 
\newcommand{\fitDfiveRWowaSigmaEightComb}{\ensuremath{0.8094}} 
\newcommand{\fitDfiveRWowaTau}{\ensuremath{0.0597}} 
\newcommand{\fitDfiveRWowaTheta}{\ensuremath{1.04173}} 
\newcommand{\fitDfiveRWowaTilt}{\ensuremath{0.9730}} 
\newcommand{\fitDfiveRWowaWa}{\ensuremath{-0.550}} 
\newcommand{\fitDfiveRWowaWzero}{\ensuremath{-0.840}} 
\newcommand{\fitDfourRLCDMBaryon}{\ensuremath{0.02254}} 
\newcommand{\fitDfourRLCDMChi}{\ensuremath{822.0}} 
\newcommand{\fitDfourRLCDMChiAct}{\ensuremath{122.1}} 
\newcommand{\fitDfourRLCDMChiActLens}{\ensuremath{13.9}} 
\newcommand{\fitDfourRLCDMChiBao}{\ensuremath{12.5}} 
\newcommand{\fitDfourRLCDMChiLowEE}{\ensuremath{391.1}} 
\newcommand{\fitDfourRLCDMChiLowTT}{\ensuremath{21.8}} 
\newcommand{\fitDfourRLCDMChiPlanckCut}{\ensuremath{221.0}} 
\newcommand{\fitDfourRLCDMChiPlanckLens}{\ensuremath{8.3}} 
\newcommand{\fitDfourRLCDMChiSn}{\ensuremath{30.6}} 
\newcommand{\fitDfourRLCDMDarkMatter}{\ensuremath{0.11739}} 
\newcommand{\fitDfourRLCDMHubble}{\ensuremath{68.27}} 
\newcommand{\fitDfourRLCDMLogA}{\ensuremath{3.0597}} 
\newcommand{\fitDfourRLCDMSeightComb}{\ensuremath{0.8132}} 
\newcommand{\fitDfourRLCDMSigmaEightComb}{\ensuremath{0.8110}} 
\newcommand{\fitDfourRLCDMTau}{\ensuremath{0.0629}} 
\newcommand{\fitDfourRLCDMTheta}{\ensuremath{1.04178}} 
\newcommand{\fitDfourRLCDMTilt}{\ensuremath{0.9747}} 
\newcommand{\fitDfourRLightBaryon}{\ensuremath{0.02246}} 
\newcommand{\fitDfourRLightBetaScaled}{\ensuremath{4.07}} 
\newcommand{\fitDfourRLightChi}{\ensuremath{813.5}} 
\newcommand{\fitDfourRLightChiAct}{\ensuremath{120.7}} 
\newcommand{\fitDfourRLightChiActLens}{\ensuremath{13.9}} 
\newcommand{\fitDfourRLightChiBao}{\ensuremath{8.7}} 
\newcommand{\fitDfourRLightChiLowEE}{\ensuremath{390.4}} 
\newcommand{\fitDfourRLightChiLowTT}{\ensuremath{22.5}} 
\newcommand{\fitDfourRLightChiPlanckCut}{\ensuremath{221.1}} 
\newcommand{\fitDfourRLightChiPlanckLens}{\ensuremath{8.6}} 
\newcommand{\fitDfourRLightChiSn}{\ensuremath{27.6}} 
\newcommand{\fitDfourRLightHubble}{\ensuremath{67.63}} 
\newcommand{\fitDfourRLightLogA}{\ensuremath{3.0537}} 
\newcommand{\fitDfourRLightMass}{\ensuremath{2.17}} 
\newcommand{\fitDfourRLightSeightComb}{\ensuremath{0.8267}} 
\newcommand{\fitDfourRLightSigmaEightComb}{\ensuremath{0.8161}} 
\newcommand{\fitDfourRLightTau}{\ensuremath{0.0597}} 
\newcommand{\fitDfourRLightTheta}{\ensuremath{1.04166}} 
\newcommand{\fitDfourRLightTilt}{\ensuremath{0.9726}} 
\newcommand{\fitDfourRWowaBaryon}{\ensuremath{0.02251}} 
\newcommand{\fitDfourRWowaChi}{\ensuremath{811.0}} 
\newcommand{\fitDfourRWowaChiAct}{\ensuremath{120.4}} 
\newcommand{\fitDfourRWowaChiActLens}{\ensuremath{13.8}} 
\newcommand{\fitDfourRWowaChiBao}{\ensuremath{8.5}} 
\newcommand{\fitDfourRWowaChiLowEE}{\ensuremath{390.4}} 
\newcommand{\fitDfourRWowaChiLowTT}{\ensuremath{22.0}} 
\newcommand{\fitDfourRWowaChiPlanckCut}{\ensuremath{220.9}} 
\newcommand{\fitDfourRWowaChiPlanckLens}{\ensuremath{8.4}} 
\newcommand{\fitDfourRWowaChiSn}{\ensuremath{26.6}} 
\newcommand{\fitDfourRWowaDarkMatter}{\ensuremath{0.11824}} 
\newcommand{\fitDfourRWowaHubble}{\ensuremath{66.90}} 
\newcommand{\fitDfourRWowaLogA}{\ensuremath{3.0512}} 
\newcommand{\fitDfourRWowaSeightComb}{\ensuremath{0.8256}} 
\newcommand{\fitDfourRWowaSigmaEightComb}{\ensuremath{0.8046}} 
\newcommand{\fitDfourRWowaTau}{\ensuremath{0.0598}} 
\newcommand{\fitDfourRWowaTheta}{\ensuremath{1.04173}} 
\newcommand{\fitDfourRWowaTilt}{\ensuremath{0.9729}} 
\newcommand{\fitDfourRWowaWa}{\ensuremath{-0.692}} 
\newcommand{\fitDfourRWowaWzero}{\ensuremath{-0.783}} 

\newcommand{\dchiDfourLMassless}{\ensuremath{-2.58}} 
\newcommand{\dchiDfourLUncoupled}{\ensuremath{-1.50}} 
\newcommand{\fitDfourLMasslessBaryon}{\ensuremath{0.02246}} 
\newcommand{\fitDfourLMasslessBetaScaled}{\ensuremath{2.66}} 
\newcommand{\fitDfourLMasslessChi}{\ensuremath{817.2}} 
\newcommand{\fitDfourLMasslessHubble}{\ensuremath{68.79}} 
\newcommand{\fitDfourLMasslessLogA}{\ensuremath{3.0532}} 
\newcommand{\fitDfourLMasslessSeightComb}{\ensuremath{0.8207}} 
\newcommand{\fitDfourLMasslessSigmaEightComb}{\ensuremath{0.8258}} 
\newcommand{\fitDfourLMasslessTau}{\ensuremath{0.0594}} 
\newcommand{\fitDfourLMasslessTheta}{\ensuremath{1.04168}} 
\newcommand{\fitDfourLMasslessTilt}{\ensuremath{0.9724}} 
\newcommand{\fitDfourLUncoupledBaryon}{\ensuremath{0.02256}} 
\newcommand{\fitDfourLUncoupledChi}{\ensuremath{818.3}} 
\newcommand{\fitDfourLUncoupledDarkMatter}{\ensuremath{0.11714}} 
\newcommand{\fitDfourLUncoupledHubble}{\ensuremath{67.31}} 
\newcommand{\fitDfourLUncoupledLogA}{\ensuremath{3.0618}} 
\newcommand{\fitDfourLUncoupledMass}{\ensuremath{2.02}} 
\newcommand{\fitDfourLUncoupledPhiIni}{\ensuremath{0.42}} 
\newcommand{\fitDfourLUncoupledSeight}{\ensuremath{0.8145}} 
\newcommand{\fitDfourLUncoupledSigmaEight}{\ensuremath{0.8016}} 
\newcommand{\fitDfourLUncoupledTau}{\ensuremath{0.0640}} 
\newcommand{\fitDfourLUncoupledTheta}{\ensuremath{1.04184}} 
\newcommand{\fitDfourLUncoupledTilt}{\ensuremath{0.9759}} 

\newcommand{\dchiDfiveLMassless}{\ensuremath{-1.40}} 
\newcommand{\dchiDfiveLUncoupled}{\ensuremath{-6.80}} 
\newcommand{\fitDfiveLMasslessBaryon}{\ensuremath{0.02246}} 
\newcommand{\fitDfiveLMasslessBetaScaled}{\ensuremath{2.01}} 
\newcommand{\fitDfiveLMasslessChi}{\ensuremath{2439.5}} 
\newcommand{\fitDfiveLMasslessHubble}{\ensuremath{68.51}} 
\newcommand{\fitDfiveLMasslessLogA}{\ensuremath{3.0531}} 
\newcommand{\fitDfiveLMasslessSeightComb}{\ensuremath{0.8222}} 
\newcommand{\fitDfiveLMasslessSigmaEightComb}{\ensuremath{0.8226}} 
\newcommand{\fitDfiveLMasslessTau}{\ensuremath{0.0595}} 
\newcommand{\fitDfiveLMasslessTheta}{\ensuremath{1.04168}} 
\newcommand{\fitDfiveLMasslessTilt}{\ensuremath{0.9722}} 
\newcommand{\fitDfiveLUncoupledBaryon}{\ensuremath{0.02255}} 
\newcommand{\fitDfiveLUncoupledChi}{\ensuremath{2434.1}} 
\newcommand{\fitDfiveLUncoupledDarkMatter}{\ensuremath{0.11711}} 
\newcommand{\fitDfiveLUncoupledHubble}{\ensuremath{66.68}} 
\newcommand{\fitDfiveLUncoupledLogA}{\ensuremath{3.0590}} 
\newcommand{\fitDfiveLUncoupledMass}{\ensuremath{1.00}} 
\newcommand{\fitDfiveLUncoupledPhiIni}{\ensuremath{1.81}} 
\newcommand{\fitDfiveLUncoupledSeight}{\ensuremath{0.8152}} 
\newcommand{\fitDfiveLUncoupledSigmaEight}{\ensuremath{0.7949}} 
\newcommand{\fitDfiveLUncoupledTau}{\ensuremath{0.0640}} 
\newcommand{\fitDfiveLUncoupledTheta}{\ensuremath{1.04181}} 
\newcommand{\fitDfiveLUncoupledTilt}{\ensuremath{0.9760}} 

\newcommand{\dchiDfourRMassless}{\ensuremath{-2.90}} 
\newcommand{\dchiDfourRUncoupled}{\ensuremath{-0.54}} 
\newcommand{\fitDfourRMasslessBaryon}{\ensuremath{0.02247}} 
\newcommand{\fitDfourRMasslessBetaScaled}{\ensuremath{2.75}} 
\newcommand{\fitDfourRMasslessChi}{\ensuremath{819.1}} 
\newcommand{\fitDfourRMasslessHubble}{\ensuremath{68.87}} 
\newcommand{\fitDfourRMasslessLogA}{\ensuremath{3.0532}} 
\newcommand{\fitDfourRMasslessSeightComb}{\ensuremath{0.8194}} 
\newcommand{\fitDfourRMasslessSigmaEightComb}{\ensuremath{0.8258}} 
\newcommand{\fitDfourRMasslessTau}{\ensuremath{0.0595}} 
\newcommand{\fitDfourRMasslessTheta}{\ensuremath{1.04168}} 
\newcommand{\fitDfourRMasslessTilt}{\ensuremath{0.9722}} 
\newcommand{\fitDfourRUncoupledBaryon}{\ensuremath{0.02255}} 
\newcommand{\fitDfourRUncoupledChi}{\ensuremath{821.4}} 
\newcommand{\fitDfourRUncoupledDarkMatter}{\ensuremath{0.11712}} 
\newcommand{\fitDfourRUncoupledHubble}{\ensuremath{67.80}} 
\newcommand{\fitDfourRUncoupledLogA}{\ensuremath{3.0594}} 
\newcommand{\fitDfourRUncoupledMass}{\ensuremath{0.98}} 
\newcommand{\fitDfourRUncoupledPhiIni}{\ensuremath{1.06}} 
\newcommand{\fitDfourRUncoupledSeight}{\ensuremath{0.8121}} 
\newcommand{\fitDfourRUncoupledSigmaEight}{\ensuremath{0.8052}} 
\newcommand{\fitDfourRUncoupledTau}{\ensuremath{0.0640}} 
\newcommand{\fitDfourRUncoupledTheta}{\ensuremath{1.04181}} 
\newcommand{\fitDfourRUncoupledTilt}{\ensuremath{0.9760}} 

\newcommand{\dchiDfiveRMassless}{\ensuremath{-2.08}} 
\newcommand{\dchiDfiveRUncoupled}{\ensuremath{-2.54}} 
\newcommand{\fitDfiveRMasslessBaryon}{\ensuremath{0.02246}} 
\newcommand{\fitDfiveRMasslessBetaScaled}{\ensuremath{2.57}} 
\newcommand{\fitDfiveRMasslessChi}{\ensuremath{2424.4}} 
\newcommand{\fitDfiveRMasslessHubble}{\ensuremath{68.76}} 
\newcommand{\fitDfiveRMasslessLogA}{\ensuremath{3.0531}} 
\newcommand{\fitDfiveRMasslessSeightComb}{\ensuremath{0.8204}} 
\newcommand{\fitDfiveRMasslessSigmaEightComb}{\ensuremath{0.8251}} 
\newcommand{\fitDfiveRMasslessTau}{\ensuremath{0.0594}} 
\newcommand{\fitDfiveRMasslessTheta}{\ensuremath{1.04168}} 
\newcommand{\fitDfiveRMasslessTilt}{\ensuremath{0.9720}} 
\newcommand{\fitDfiveRUncoupledBaryon}{\ensuremath{0.02255}} 
\newcommand{\fitDfiveRUncoupledChi}{\ensuremath{2423.9}} 
\newcommand{\fitDfiveRUncoupledDarkMatter}{\ensuremath{0.11713}} 
\newcommand{\fitDfiveRUncoupledHubble}{\ensuremath{67.46}} 
\newcommand{\fitDfiveRUncoupledLogA}{\ensuremath{3.0595}} 
\newcommand{\fitDfiveRUncoupledMass}{\ensuremath{1.13}} 
\newcommand{\fitDfiveRUncoupledPhiIni}{\ensuremath{1.04}} 
\newcommand{\fitDfiveRUncoupledSeight}{\ensuremath{0.8133}} 
\newcommand{\fitDfiveRUncoupledSigmaEight}{\ensuremath{0.8022}} 
\newcommand{\fitDfiveRUncoupledTau}{\ensuremath{0.0640}} 
\newcommand{\fitDfiveRUncoupledTheta}{\ensuremath{1.04181}} 
\newcommand{\fitDfiveRUncoupledTilt}{\ensuremath{0.9761}} 

\newcommand{\fitDtwoSLCDMTheta}{\ensuremath{1.04184}} 
\newcommand{\fitDtwoSLCDMBaryon}{\ensuremath{0.02256}} 
\newcommand{\fitDtwoSLCDMDarkMatter}{\ensuremath{0.11725}} 
\newcommand{\fitDtwoSLCDMLogA}{\ensuremath{3.0562}} 
\newcommand{\fitDtwoSLCDMTilt}{\ensuremath{0.9755}} 
\newcommand{\fitDtwoSLCDMTau}{\ensuremath{0.0620}} 
\newcommand{\fitDtwoSLCDMHubble}{\ensuremath{68.36}} 
\newcommand{\fitDtwoSLCDMSigmaEightComb}{\ensuremath{0.8093}} 
\newcommand{\fitDtwoSLCDMSeightComb}{\ensuremath{0.8100}} 
\newcommand{\fitDtwoSLightTheta}{\ensuremath{1.04165}} 
\newcommand{\fitDtwoSLightBaryon}{\ensuremath{0.02245}} 
\newcommand{\fitDtwoSLightLogA}{\ensuremath{3.0528}} 
\newcommand{\fitDtwoSLightTilt}{\ensuremath{0.9715}} 
\newcommand{\fitDtwoSLightTau}{\ensuremath{0.0584}} 
\newcommand{\fitDtwoSLightHubble}{\ensuremath{67.49}} 
\newcommand{\fitDtwoSLightSigmaEightComb}{\ensuremath{0.8183}} 
\newcommand{\fitDtwoSLightSeightComb}{\ensuremath{0.8313}} 
\newcommand{\fitDtwoSLightBetaScaled}{\ensuremath{4.79}} 
\newcommand{\fitDtwoSLightMass}{\ensuremath{2.15}} 
\newcommand{\fitDtwoSWowaTheta}{\ensuremath{1.04168}} 
\newcommand{\fitDtwoSWowaBaryon}{\ensuremath{0.02248}} 
\newcommand{\fitDtwoSWowaDarkMatter}{\ensuremath{0.11900}} 
\newcommand{\fitDtwoSWowaLogA}{\ensuremath{3.0541}} 
\newcommand{\fitDtwoSWowaTilt}{\ensuremath{0.9715}} 
\newcommand{\fitDtwoSWowaTau}{\ensuremath{0.0595}} 
\newcommand{\fitDtwoSWowaHubble}{\ensuremath{64.06}} 
\newcommand{\fitDtwoSWowaSigmaEightComb}{\ensuremath{0.7872}} 
\newcommand{\fitDtwoSWowaSeightComb}{\ensuremath{0.8459}} 
\newcommand{\fitDtwoSWowaWzero}{\ensuremath{-0.484}} 
\newcommand{\fitDtwoSWowaWa}{\ensuremath{-1.505}} 

\newcommand{\dchiDtwoSMassless}{\ensuremath{-3.60}} 
\newcommand{\dchiDtwoSUncoupled}{\ensuremath{-0.13}} 
\newcommand{\fitDtwoSMasslessBaryon}{\ensuremath{0.02246}} 
\newcommand{\fitDtwoSMasslessBetaScaled}{\ensuremath{3.19}} 
\newcommand{\fitDtwoSMasslessChi}{\ensuremath{765.3}} 
\newcommand{\fitDtwoSMasslessHubble}{\ensuremath{69.01}} 
\newcommand{\fitDtwoSMasslessLogA}{\ensuremath{3.0549}} 
\newcommand{\fitDtwoSMasslessSeightComb}{\ensuremath{0.8206}} 
\newcommand{\fitDtwoSMasslessSigmaEightComb}{\ensuremath{0.8293}} 
\newcommand{\fitDtwoSMasslessTau}{\ensuremath{0.0603}} 
\newcommand{\fitDtwoSMasslessTheta}{\ensuremath{1.04169}} 
\newcommand{\fitDtwoSMasslessTilt}{\ensuremath{0.9724}} 
\newcommand{\fitDtwoSUncoupledBaryon}{\ensuremath{0.02255}} 
\newcommand{\fitDtwoSUncoupledChi}{\ensuremath{768.7}} 
\newcommand{\fitDtwoSUncoupledDarkMatter}{\ensuremath{0.11711}} 
\newcommand{\fitDtwoSUncoupledHubble}{\ensuremath{68.39}} 
\newcommand{\fitDtwoSUncoupledLogA}{\ensuremath{3.0564}} 
\newcommand{\fitDtwoSUncoupledMass}{\ensuremath{0.06}} 
\newcommand{\fitDtwoSUncoupledPhiIni}{\ensuremath{0.31}} 
\newcommand{\fitDtwoSUncoupledSeight}{\ensuremath{0.8090}} 
\newcommand{\fitDtwoSUncoupledSigmaEight}{\ensuremath{0.8091}} 
\newcommand{\fitDtwoSUncoupledTau}{\ensuremath{0.0627}} 
\newcommand{\fitDtwoSUncoupledTheta}{\ensuremath{1.04181}} 
\newcommand{\fitDtwoSUncoupledTilt}{\ensuremath{0.9760}} 

\newcommand{\fitDfiveLMasslessChiAct}{\ensuremath{120.6}} 
\newcommand{\fitDfiveLMasslessChiActLens}{\ensuremath{13.8}} 
\newcommand{\fitDfiveLMasslessChiBao}{\ensuremath{12.3}} 
\newcommand{\fitDfiveLMasslessChiLowEE}{\ensuremath{390.4}} 
\newcommand{\fitDfiveLMasslessChiLowTT}{\ensuremath{22.4}} 
\newcommand{\fitDfiveLMasslessChiPlanckCut}{\ensuremath{221.1}} 
\newcommand{\fitDfiveLMasslessChiPlanckLens}{\ensuremath{8.6}} 
\newcommand{\fitDfiveLMasslessChiSn}{\ensuremath{1650.3}} 
\newcommand{\fitDfiveLUncoupledChiAct}{\ensuremath{122.9}} 
\newcommand{\fitDfiveLUncoupledChiActLens}{\ensuremath{15.2}} 
\newcommand{\fitDfiveLUncoupledChiBao}{\ensuremath{13.5}} 
\newcommand{\fitDfiveLUncoupledChiLowEE}{\ensuremath{391.4}} 
\newcommand{\fitDfiveLUncoupledChiLowTT}{\ensuremath{21.7}} 
\newcommand{\fitDfiveLUncoupledChiPlanckCut}{\ensuremath{221.5}} 
\newcommand{\fitDfiveLUncoupledChiPlanckLens}{\ensuremath{8.5}} 
\newcommand{\fitDfiveLUncoupledChiSn}{\ensuremath{1639.0}} 
\newcommand{\fitDfiveRMasslessChiAct}{\ensuremath{120.8}} 
\newcommand{\fitDfiveRMasslessChiActLens}{\ensuremath{13.9}} 
\newcommand{\fitDfiveRMasslessChiBao}{\ensuremath{11.0}} 
\newcommand{\fitDfiveRMasslessChiLowEE}{\ensuremath{390.3}} 
\newcommand{\fitDfiveRMasslessChiLowTT}{\ensuremath{22.5}} 
\newcommand{\fitDfiveRMasslessChiPlanckCut}{\ensuremath{220.9}} 
\newcommand{\fitDfiveRMasslessChiPlanckLens}{\ensuremath{8.5}} 
\newcommand{\fitDfiveRMasslessChiSn}{\ensuremath{1636.4}} 
\newcommand{\fitDfiveRUncoupledChiAct}{\ensuremath{122.7}} 
\newcommand{\fitDfiveRUncoupledChiActLens}{\ensuremath{14.7}} 
\newcommand{\fitDfiveRUncoupledChiBao}{\ensuremath{12.2}} 
\newcommand{\fitDfiveRUncoupledChiLowEE}{\ensuremath{391.4}} 
\newcommand{\fitDfiveRUncoupledChiLowTT}{\ensuremath{21.7}} 
\newcommand{\fitDfiveRUncoupledChiPlanckCut}{\ensuremath{221.6}} 
\newcommand{\fitDfiveRUncoupledChiPlanckLens}{\ensuremath{8.4}} 
\newcommand{\fitDfiveRUncoupledChiSn}{\ensuremath{1631.0}} 
\newcommand{\fitDfourLMasslessChiAct}{\ensuremath{120.6}} 
\newcommand{\fitDfourLMasslessChiActLens}{\ensuremath{13.8}} 
\newcommand{\fitDfourLMasslessChiBao}{\ensuremath{10.9}} 
\newcommand{\fitDfourLMasslessChiLowEE}{\ensuremath{390.3}} 
\newcommand{\fitDfourLMasslessChiLowTT}{\ensuremath{22.4}} 
\newcommand{\fitDfourLMasslessChiPlanckCut}{\ensuremath{221.1}} 
\newcommand{\fitDfourLMasslessChiPlanckLens}{\ensuremath{8.6}} 
\newcommand{\fitDfourLMasslessChiSn}{\ensuremath{29.2}} 
\newcommand{\fitDfourLUncoupledChiAct}{\ensuremath{122.7}} 
\newcommand{\fitDfourLUncoupledChiActLens}{\ensuremath{14.1}} 
\newcommand{\fitDfourLUncoupledChiBao}{\ensuremath{12.8}} 
\newcommand{\fitDfourLUncoupledChiLowEE}{\ensuremath{391.4}} 
\newcommand{\fitDfourLUncoupledChiLowTT}{\ensuremath{21.7}} 
\newcommand{\fitDfourLUncoupledChiPlanckCut}{\ensuremath{221.5}} 
\newcommand{\fitDfourLUncoupledChiPlanckLens}{\ensuremath{8.3}} 
\newcommand{\fitDfourLUncoupledChiSn}{\ensuremath{24.8}} 
\newcommand{\fitDfourRMasslessChiAct}{\ensuremath{120.7}} 
\newcommand{\fitDfourRMasslessChiActLens}{\ensuremath{13.9}} 
\newcommand{\fitDfourRMasslessChiBao}{\ensuremath{10.7}} 
\newcommand{\fitDfourRMasslessChiLowEE}{\ensuremath{390.3}} 
\newcommand{\fitDfourRMasslessChiLowTT}{\ensuremath{22.5}} 
\newcommand{\fitDfourRMasslessChiPlanckCut}{\ensuremath{221.0}} 
\newcommand{\fitDfourRMasslessChiPlanckLens}{\ensuremath{8.5}} 
\newcommand{\fitDfourRMasslessChiSn}{\ensuremath{31.3}} 
\newcommand{\fitDfourRUncoupledChiAct}{\ensuremath{122.7}} 
\newcommand{\fitDfourRUncoupledChiActLens}{\ensuremath{14.6}} 
\newcommand{\fitDfourRUncoupledChiBao}{\ensuremath{11.8}} 
\newcommand{\fitDfourRUncoupledChiLowEE}{\ensuremath{391.4}} 
\newcommand{\fitDfourRUncoupledChiLowTT}{\ensuremath{21.7}} 
\newcommand{\fitDfourRUncoupledChiPlanckCut}{\ensuremath{221.4}} 
\newcommand{\fitDfourRUncoupledChiPlanckLens}{\ensuremath{8.4}} 
\newcommand{\fitDfourRUncoupledChiSn}{\ensuremath{29.1}} 

\newcommand{\fitDtwoSMasslessChiAct}{\ensuremath{120.5}} 
\newcommand{\fitDtwoSMasslessChiPlanckCut}{\ensuremath{221.2}} 
\newcommand{\fitDtwoSMasslessChiLowTT}{\ensuremath{22.5}} 
\newcommand{\fitDtwoSMasslessChiLowEE}{\ensuremath{390.5}} 
\newcommand{\fitDtwoSMasslessChiBao}{\ensuremath{10.5}} 
\newcommand{\dchiDtwoSMasslessLight}{\ensuremath{+1.94}} 
\newcommand{\dchiDtwoSMasslessLightBao}{\ensuremath{+1.93}} 
\newcommand{\dchiDthreeLLightActLens}{\ensuremath{+0.02}} 
\newcommand{\dchiDthreeLLightPlanckLens}{\ensuremath{+0.29}} 
\newcommand{\lensDthreeCoupledEnhancement}{\ensuremath{2\text{--}2.5}} 
\newcommand{\lensBandpowerFractionalErrors}{\ensuremath{4\text{--}14}} 

\newcommand{\fitDthreeLUncoupledChi}{\ensuremath{2195.9}} 
\newcommand{\fitDtwoSUncoupledChiAct}{\ensuremath{122.9}} 
\newcommand{\fitDtwoSUncoupledChiPlanckCut}{\ensuremath{221.5}} 
\newcommand{\fitDtwoSUncoupledChiLowTT}{\ensuremath{21.6}} 
\newcommand{\fitDtwoSUncoupledChiLowEE}{\ensuremath{391.0}} 
\newcommand{\fitDtwoSUncoupledChiBao}{\ensuremath{11.5}} 
\newcommand{\fitDthreeLUncoupledChiAct}{\ensuremath{122.3}} 
\newcommand{\fitDthreeLUncoupledChiPlanckCut}{\ensuremath{221.0}} 
\newcommand{\fitDthreeLUncoupledChiLowTT}{\ensuremath{21.8}} 
\newcommand{\fitDthreeLUncoupledChiLowEE}{\ensuremath{391.4}} 
\newcommand{\fitDthreeLUncoupledChiActLens}{\ensuremath{14.0}} 
\newcommand{\fitDthreeLUncoupledChiPlanckLens}{\ensuremath{8.3}} 
\newcommand{\fitDthreeLUncoupledChiBao}{\ensuremath{13.0}} 
\newcommand{\fitDthreeLUncoupledChiSn}{\ensuremath{1403.3}} 
\newcommand{\dchiDthreeLUncoupledSn}{\ensuremath{-2.47}} 

\newcommand{\fitDfiveLLightDarkMatterToday}{\ensuremath{0.11778}} 
\newcommand{\fitDfourLLightDarkMatterToday}{\ensuremath{0.11801}} 
\newcommand{\fitDthreeLLightDarkMatterToday}{\ensuremath{0.11766}} 
\newcommand{\fitDthreeLMasslessDarkMatterToday}{\ensuremath{0.11713}} 
\newcommand{\fitDfiveRLightDarkMatterToday}{\ensuremath{0.11773}} 
\newcommand{\fitDfourRLightDarkMatterToday}{\ensuremath{0.11768}} 
\newcommand{\fitDfourLMasslessDarkMatterToday}{\ensuremath{0.11713}} 
\newcommand{\fitDfiveLMasslessDarkMatterToday}{\ensuremath{0.11756}} 
\newcommand{\fitDfourRMasslessDarkMatterToday}{\ensuremath{0.11700}} 
\newcommand{\fitDfiveRMasslessDarkMatterToday}{\ensuremath{0.11716}} 
\newcommand{\fitDtwoSLightDarkMatterToday}{\ensuremath{0.11795}} 
\newcommand{\fitDtwoSMasslessDarkMatterToday}{\ensuremath{0.11682}} 

\newcommand{\baoZBGS}{\ensuremath{0.295}}
\newcommand{\baoDtwoSLightBGS}{\ensuremath{0.00}}
\newcommand{\baoDtwoSMasslessBGS}{\ensuremath{0.31}}
\newcommand{\baoDtwoSDiffBGS}{\ensuremath{-0.31}}
\newcommand{\baoDthreeLLightBGS}{\ensuremath{0.01}}
\newcommand{\baoDthreeLMasslessBGS}{\ensuremath{0.10}}
\newcommand{\baoDthreeLDiffBGS}{\ensuremath{-0.09}}

\newcommand{\baoZLRGone}{\ensuremath{0.510}}
\newcommand{\baoDtwoSLightLRGone}{\ensuremath{2.97}}
\newcommand{\baoDtwoSMasslessLRGone}{\ensuremath{4.33}}
\newcommand{\baoDtwoSDiffLRGone}{\ensuremath{-1.36}}
\newcommand{\baoDthreeLLightLRGone}{\ensuremath{3.21}}
\newcommand{\baoDthreeLMasslessLRGone}{\ensuremath{3.90}}
\newcommand{\baoDthreeLDiffLRGone}{\ensuremath{-0.69}}

\newcommand{\baoZLRGtwo}{\ensuremath{0.706}}
\newcommand{\baoDtwoSLightLRGtwo}{\ensuremath{2.66}}
\newcommand{\baoDtwoSMasslessLRGtwo}{\ensuremath{4.23}}
\newcommand{\baoDtwoSDiffLRGtwo}{\ensuremath{-1.57}}
\newcommand{\baoDthreeLLightLRGtwo}{\ensuremath{2.82}}
\newcommand{\baoDthreeLMasslessLRGtwo}{\ensuremath{4.98}}
\newcommand{\baoDthreeLDiffLRGtwo}{\ensuremath{-2.16}}

\newcommand{\baoZLRGthreeELGone}{\ensuremath{0.934}}
\newcommand{\baoDtwoSLightLRGthreeELGone}{\ensuremath{1.60}}
\newcommand{\baoDtwoSMasslessLRGthreeELGone}{\ensuremath{0.68}}
\newcommand{\baoDtwoSDiffLRGthreeELGone}{\ensuremath{+0.92}}
\newcommand{\baoDthreeLLightLRGthreeELGone}{\ensuremath{1.40}}
\newcommand{\baoDthreeLMasslessLRGthreeELGone}{\ensuremath{0.96}}
\newcommand{\baoDthreeLDiffLRGthreeELGone}{\ensuremath{+0.44}}

\newcommand{\baoZELGtwo}{\ensuremath{1.321}}
\newcommand{\baoDtwoSLightELGtwo}{\ensuremath{0.51}}
\newcommand{\baoDtwoSMasslessELGtwo}{\ensuremath{0.34}}
\newcommand{\baoDtwoSDiffELGtwo}{\ensuremath{+0.17}}
\newcommand{\baoDthreeLLightELGtwo}{\ensuremath{0.47}}
\newcommand{\baoDthreeLMasslessELGtwo}{\ensuremath{0.45}}
\newcommand{\baoDthreeLDiffELGtwo}{\ensuremath{+0.02}}

\newcommand{\baoZQSO}{\ensuremath{1.484}}
\newcommand{\baoDtwoSLightQSO}{\ensuremath{0.74}}
\newcommand{\baoDtwoSMasslessQSO}{\ensuremath{0.56}}
\newcommand{\baoDtwoSDiffQSO}{\ensuremath{+0.18}}
\newcommand{\baoDthreeLLightQSO}{\ensuremath{0.72}}
\newcommand{\baoDthreeLMasslessQSO}{\ensuremath{0.48}}
\newcommand{\baoDthreeLDiffQSO}{\ensuremath{+0.23}}

\newcommand{\baoZLya}{\ensuremath{2.330}}
\newcommand{\baoDtwoSLightLya}{\ensuremath{0.11}}
\newcommand{\baoDtwoSMasslessLya}{\ensuremath{0.08}}
\newcommand{\baoDtwoSDiffLya}{\ensuremath{+0.04}}
\newcommand{\baoDthreeLLightLya}{\ensuremath{0.11}}
\newcommand{\baoDthreeLMasslessLya}{\ensuremath{0.05}}
\newcommand{\baoDthreeLDiffLya}{\ensuremath{+0.06}}

\newcommand{\baoDtwoSLightTotal}{\ensuremath{8.60}}
\newcommand{\baoDtwoSMasslessTotal}{\ensuremath{10.52}}
\newcommand{\baoDtwoSDiffTotal}{\ensuremath{-1.93}}
\newcommand{\baoDthreeLLightTotal}{\ensuremath{8.73}}
\newcommand{\baoDthreeLMasslessTotal}{\ensuremath{10.92}}
\newcommand{\baoDthreeLDiffTotal}{\ensuremath{-2.19}}

\begin{document}

\preprint{UT-WI-42-2026}

\title{A Hubble-Scale Dark Force and the Apparent DESI Phantom Crossing}

\author{Zackaria Chacko\orcidlink{0000-0002-7321-8073}}
\email{zchacko@umd.edu}
\affiliation{Maryland Center for Fundamental Physics, Department of Physics,
University of Maryland, College Park, MD 20742, USA}

\author{Can Kilic\orcidlink{0000-0002-9293-1712}}
\email{kilic@physics.utexas.edu}
\affiliation{Theory Group, Weinberg Institute for Theoretical Physics,
University of Texas at Austin, Austin, TX 78712, USA}

\author{Gustavo Marques-Tavares\orcidlink{0000-0002-1861-7936}}
\email{g.marques@utah.edu}
\affiliation{Department of Physics and Astronomy, University of Utah,
Salt Lake City, UT 84112, USA}

\author{Shourya Mukherjee\orcidlink{0000-0003-0372-5640}}
\email{mshourya@umd.edu}
\affiliation{Maryland Center for Fundamental Physics, Department of Physics,
University of Maryland, College Park, MD 20742, USA}

\author{Taewook Youn\orcidlink{0000-0003-2229-5025}}
\email{taewookyoun@fas.harvard.edu}
\affiliation{Gravity, Spacetime, and Particle Physics (GRASP) Initiative,
Harvard University, 17 Oxford Street, Cambridge, MA 02138, USA}
\affiliation{School of Physics, Korea Institute for Advanced Study, Seoul 02455, Republic of Korea}

\begin{abstract}
When a scalar field has a Yukawa interaction with dark matter in an expanding universe, the dark matter density acts as a source for the scalar, displacing it from its vacuum minimum. As the universe expands, the dilution of the dark matter density causes the scalar to evolve with time. The evolution of such a scalar field and the associated change in the dark matter mass can mimic an evolving equation of state for dark energy in standard cosmological fits. We consider an ultralight scalar field with a mass comparable to $H_0$ and show that its non-monotonic evolution can give rise to an apparent phantom crossing at late times. Joint fits to CMB spectra and lensing, DESI DR2 baryon acoustic oscillations, and supernovae favor such a scenario over $\Lambda$CDM, with $\Delta\chi^2=\dchiDthreeLLight$, $\dchiDfourRLight$, and $\dchiDfiveRLight$ for Pantheon+, Union3.1, and DES-Dovekie, respectively. The overall quality of fit is comparable to that of the phenomenological $w_0w_a$ model, with the same number of parameters.
\end{abstract}

\maketitle

\section{Introduction}

Over the last decade, as the precision of cosmological measurements has improved, tensions with \lcdm have started to emerge. Measurements of the late-time expansion history from the DESI Baryon Acoustic Oscillations (BAO)  data disagree with the predictions of \lcdm as inferred from the Cosmic Microwave Background (CMB) and from the expansion history measured by Type Ia Supernovae (SN)~\cite{DESI:2024mwx,DESI:2025zgx,Planck:2018vyg,AtacamaCosmologyTelescope:2025blo,SPT-3G:2025bzu,Brout:2022vxf,Rubin:2023jdq,DES:2024jxu}. This disagreement is most directly visible in the different best-fit values of $\Omega_m$ from these datasets: the DESI BAO data prefer smaller values than the CMB, while the SN data prefers slightly larger values. 
When the dark energy equation of state is parametrized in the Chevallier--Polarski--Linder (CPL) form, $w(a)=w_0+w_a(1-a)$~\cite{Chevallier:2000qy,Linder:2002et}, the combination of CMB, BAO, and SN data prefers $(w_0,w_a)\neq(-1,0)$ at the $\sim3\sigma$ level~\cite{DESI:2025zgx,DESI:2025fii,DES:2025sig}, with $w<-1$ at $z\gtrsim0.4$ and $w>-1$ today. Such a phantom crossing is theoretically challenging to explain, as a canonical scalar field cannot cross $w=-1$~\cite{Caldwell:1999ew,Vikman:2004dc,Hu:2004kh,Caldwell:2005ai,Cai:2009zp}. The same tension feeds into the cosmological determination of the neutrino mass scale, leading to a preference for ``negative'' neutrino masses~\cite{Craig:2024tky,Green:2024xbb,Elbers:2024sha,Loverde:2024nfi,Lynch:2025ine,Elbers:2025vlz}.

Such phantom behavior, however, may only be apparent. If dark matter interacts with a light scalar, so that its mass depends on the value of the evolving scalar field, its energy density no longer redshifts as $a^{-3}$~\cite{Das:2005yj}. In such a scenario, an analysis that assumes non-interacting dark matter, with an abundance fixed by the CMB, absorbs this difference into the dark energy sector. 
A dark matter mass that decreases during matter domination leaves a deficit of dark matter at late times, which appears in the inferred dark energy density as a negative component diluting as $a^{-3}$. The inferred dark energy density then grows with time, mimicking $w<-1$, even though each individual component of the dark sector satisfies $w\geq-1$. This ``phantom mirage''~\cite{Das:2005yj,Liu:2025bss} is a common feature of interacting dark sectors.

While the $w_0w_a$ parametrization has been widely used to characterize this tension, it has recently been recognized that the main source of the anomaly arises from the discrepant preferences for the value of $\Omega_m$~\cite{Weiner:2026sfm,Zaldarriaga:2026itn,Sullivan:2026tas}. In particular, the expansion history between recombination and redshifts $z\sim2$ inferred from the CMB and high-redshift BAO data favors lower values of $\Omega_m$ than predicted by \lcdm~\cite{Weiner:2026sfm}, while SN data favor a larger $\Omega_m$ at $z\lesssim1$~~\cite{Loverde:2024nfi}. 
This points toward a preference for models in which the dark matter density evolves non-monotonically over time, as can arise from a dark matter mass that first decreases following recombination but later increases as we near the current epoch. Simple models such as decaying dark matter can reduce $\Omega_m$ at late times compared to the decoupling era, but cannot account for the larger values of $\Omega_m$ preferred by late-time SN data, and are further disfavored by CMB lensing data due to the associated decrease in clustering~\cite{Poulin:2016nat,FrancoAbellan:2021sxk,Montandon:2026vuc}.

A more promising class of solutions involves coupling dark matter to a scalar field whose cosmological evolution causes the dark matter mass to change with time, naturally realizing the phantom mirage discussed above. Several authors have studied how such a coupling can give rise to an expansion history consistent with DESI and SN data. Several of these studies have been at the background level or through an effective dark-energy description~\cite{Khoury:2025txd,Chakraborty:2025syu,LaPenna:2026avs,Antusch:2026ldp,Sapone:2026smn}, while others have incorporated the evolution of perturbations to perform a full fit to CMB, BAO, and SN data. 
The most successful fits realize an improvement over \lcdm comparable to or better than that of $w_0w_a$~\cite{Chakraborty:2024xas,Bedroya:2025fwh,Obied:2026flz,Li:2026xaz,Li:2026mbh,Gomez-Valent:2026ept,deSouza:2026qyf,Pompeu:2026zad,Babu:2026tfr,Ganguly:2026mgu,Khoury:2026svx,LaPenna:2026bcf}. However, many of these models posit nontrivial scalar potentials and coupling functions, often introducing multiple parameters or requiring a specific initial displacement of the field. It is therefore natural to ask whether the same dynamics can arise in a simpler setting.

A dark matter mass that evolves with time is a characteristic feature of models of long-range dark forces~\cite{Archidiacono:2022iuu,Bottaro:2023wkd}. In the simplest case, the force is mediated by a light scalar $\phi$ of mass $m_\phi$ with a Yukawa coupling to the Dirac fermion $\chi$ that constitutes dark matter. The corresponding terms in the Lagrangian take the form
\begin{equation}
    \mathcal{L}_{\rm dark} \supset -\bar\chi\,(m_* - y\phi)\,\chi\,
    - \frac{1}{2}m_{\phi}^2\phi^2 \; ,
\label{eq:yukawa}
\end{equation}
so that the physical dark matter mass in a background $\phi$ field is $m_\chi(\phi) = m_* - y\phi$. In the limit $m_\phi \ll H_0$, where the mediator is effectively massless, Refs.~\cite{Bottaro:2024pcb,Costa:2025kwt} showed that this long-range dark force (LRF) model can efficiently reduce the comoving dark matter density between last scattering and the redshifts probed by DESI. Crucially, this need not suppress the CMB lensing potential since the extra attractive force enhances dark matter clustering. 
This enhanced clustering largely compensates for the reduced dark matter density~\cite{Bottaro:2024pcb}, with the compensation shown to be exact at linear order in the coupling~\cite{Costa:2025kwt}. In this paper, we show that a mediator mass $m_\phi \sim H_0$, previously expected only to tighten constraints, is precisely what allows this minimal model to realize the non-monotonically evolving dark matter scenarios described above. We show that it can provide an excellent fit to cosmological data, comparable to that obtained with the phenomenological $w_0w_a$ parametrization.

To see how this simple framework can give rise to a phantom crossing, note that the dark matter density sources $\phi$, so that the instantaneous minimum of the potential sits away from the vacuum minimum at $\phi = 0$. The field remains nearly frozen by Hubble friction during radiation domination. As dark matter comes to dominate and the Hubble friction reduces, the field is driven toward larger values of $\phi$, corresponding to lower values of $m_\chi$. During this epoch, the dark matter density falls faster than $a^{-3}$, which admits an interpretation as an increasing dark energy density, i.e.\ $w<-1$. 
When $H$ decreases to $\mathcal{O}(m_\phi)$, the mass term becomes important, pulling the field back towards $\phi = 0$ and causing $m_\chi$ to increase. The inferred dark energy then crosses to $w>-1$, as the matter deficit shrinks and the kinetic energy of the scalar field grows. A scalar mass $m_\phi\sim H_0$ places this crossing at $z\lesssim1$, giving rise to the non-monotonic matter evolution favored by the data, while a cosmological constant drives the acceleration in the late universe.

Even in the absence of a scalar mass, $m_\phi = 0$, this framework still offers some relief from the DESI--CMB tension~\cite{Bottaro:2024pcb,Costa:2025kwt,Clini:2026kdj}. However, the improvement is mild, since $m_\chi$ can only decrease, causing this scenario to be disfavored by SN data~\cite{Bottaro:2024pcb}. In the other limit, $m_\phi\gg H_0$, the constraints tighten, as the oscillating scalar field contributes a dark matter component that clusters inefficiently at late times~\cite{Bottaro:2024pcb,Costa:2025kwt}. 
Ref.~\cite{Chen:2025ywv} performed a fit to the model of Eq.~(\ref{eq:yukawa}), but tracked the evolution back only to $z\sim4$, obtaining a best fit at a tachyonic $m_\phi^2$. This truncation misses the decrease of the dark matter mass between recombination and $z\sim4$, precisely the epoch in which the CMB and high-redshift BAO prefer lower $\Omega_m$. The regime $m_\phi\sim H_0$ has therefore not been fully explored.

In this paper, we show that this framework, the simplest renormalizable realization of an evolving dark matter mass, fits CMB, BAO, and SN data with an improvement over \lcdm comparable to that obtained with $w_0w_a$ and the scalar-field models discussed above. In the language of Refs.~\cite{Agrawal:2019dlm,Bedroya:2025fwh}, it realizes a fading and re-emerging dark sector, but with a cosmological constant supplying most of the dark energy, and the value of the scalar mass determining when the dark matter mass stops decreasing and starts increasing. The data prefer $m_\phi\simeq 2H_0$, so that the scalar is still transitioning from $w=-1$ to non-relativistic matter today, with a dark force at the per mille level of gravity. The improvement is robust against the choice of SN sample, is present with or without CMB lensing, and persists with reduced significance for CMB and BAO data alone. The preference relies on the interplay between the dark force and the scalar mass, since neither a coupled massless scalar $(m_\phi = 0, y \neq 0)$ nor a free massive scalar $(m_\phi \neq 0, y = 0)$ leads to a significant improvement over \lcdm.

\section{Dark matter mass evolution}

With the inclusion of a cosmological constant, the complete Lagrangian for the dark sector takes the form
\begin{equation}
\begin{aligned}
    \mathcal{L}_{\rm dark}
     &= -\rho_\Lambda+\tfrac12 g^{\mu\nu}\partial_\mu\phi\,\partial_\nu\phi -\tfrac12m_\phi^2\phi^2 \\
     &\quad+\bar\chi\bigl(i\gamma^\mu\partial_\mu-m_*+y\phi\bigr)\chi \; .
\end{aligned}
\label{eq:model}
\end{equation}
We express the dark matter mass as a function of $\phi$ in terms of the dimensionless parameter
$u\equiv y\phi/m_*$ as $m_\chi=m_*(1-u)$. We require that $u<1$ throughout the evolution so that the dark matter mass satisfies $m_\chi>0$ at all times. Conservation of particle number implies that the number density of dark matter particles dilutes as $n_\chi\propto\dmDilution$. The physical dark matter density is given by $\rho_\chi=m_\chi n_\chi$. At $\phi=0$ and separations much smaller than the force range $m_\phi^{-1}$, the strength of the Yukawa force relative to gravity is given by $\beta=2\MPl^2y^2/m_*^2$, where $\MPl$ is the reduced Planck mass~\cite{Archidiacono:2022iuu}.

\begin{figure*}[t]
    \centering
    \includegraphics[width=\linewidth]{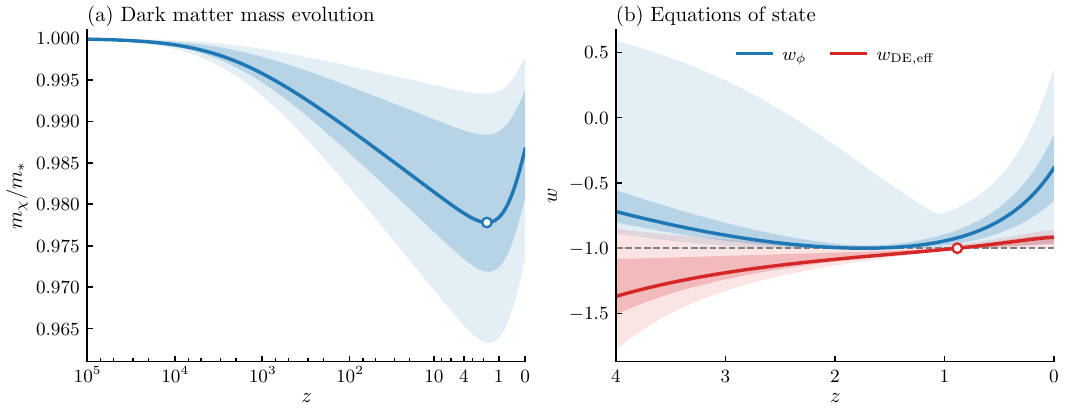}
    \caption{Evolution of the long-range force (LRF) model at its \dataset{3} best fit ($m_\phi=\fitDthreeLLightMass\,H_0$, $\beta=\fitDthreeLLightBetaScaled\times10^{-3}$). Dark and light bands show the central $1\sigma$ and $2\sigma$ posterior intervals at each redshift.
    (a) The mass ratio $m_\chi/m_*$ reaches its minimum at the turnaround of the scalar field at $z=\zTurnDthreeLLight$ (blue circle).
    (b) While $w_\phi\geq-1$, $w_{\rm DE,eff}$ crosses $-1$ at $z=\zPhantomEndDthreeLLight$ (red circle). The reconstructed density in Eq.~\eqref{eq:reconstruct} stays positive throughout panel (b). Redshift decreases to the right, with logarithmic spacing in $1+z$ in (a) and linear spacing in $z$ in (b).}
    \label{fig:mechanism}
\end{figure*}

The homogeneous field has background energy density and pressure given by
\begin{equation}
    \rho_\phi=\tfrac12\dot\phi^2+\tfrac12m_\phi^2\phi^2,\qquad
    p_\phi=\tfrac12\dot\phi^2-\tfrac12m_\phi^2\phi^2 \;,
\label{eq:rhophi}
\end{equation}
where the overdots denote derivatives with respect to cosmic time. In terms of $u$, the equation of motion is
\begin{subequations}\label{eq:sourced}
\begin{align}
    \ddot u+3H\dot u&=-m_\phi^2\,(u-u_{\min}) \;, \label{eq:displacement-evolution}\\
    u_{\min}& \equiv \frac{y^2n_\chi}{m_*m_\phi^2}=\frac{\beta\,m_*n_\chi}{2\MPl^2m_\phi^2} \;,
       \label{eq:displacement-minimum}
\end{align}
\end{subequations}
where $u_{\min}$ corresponds to the instantaneous minimum of the field's effective potential. It is shifted from the vacuum minimum at $\phi = 0$ because of the sourcing by the dark matter density and dilutes as $a^{-3}$ as the universe expands.

We set the initial value of $\phi$, which we denote by $\phi_i$, to $\phi_i=0$ deep in the radiation-dominated era.   
For the range of $\beta$ we will be interested in, this is a very good approximation to a generic initial condition as long as the initial field displacement satisfies $\phi_i \ll \MPl$. We also set $\dot{\phi} = 0$ as an initial condition. This is justified provided $m_\phi \ll H$ at these early times. These initial conditions correspond to setting $u=\dot u=0$ deep in the epoch of radiation domination.\footnote{The fit is insensitive to the initial state for $|u_i|\lesssim\mathcal{O}(10^{-3})$ ($|\phi_i|\lesssim\mathcal{O}(0.01)\,\MPl$). Any initial velocity redshifts away due to Hubble friction, so the results are also insensitive to it.}
The right-hand side of Eq.~\eqref{eq:displacement-evolution} is then dominated by the term $m_\phi^2u_{\min}$, which corresponds to a source independent of $m_\phi$ that drives the field to larger values against Hubble friction. During matter domination $u\simeq\beta\,\Omega_\chi\ln(a/a_{\rm eq})$, so that $u/u_{\min}\simeq\tfrac23\,(m_\phi^2/H^2)\ln(a/a_{\rm eq})\ll1$, and thus the field never actually reaches the minimum in the period when $H \gg m_\phi$. However, once $H\sim m_\phi$, the value of $u_{\min}$ drops below $u$. The field then turns around and starts decreasing, with the result that $m_\chi$ now increases (Fig.~\ref{fig:mechanism}). A subscript $0$ denotes present-day values, so $m_{\chi,0}=m_*(1-u_0)$ and $\rho_{\chi,0}=m_{\chi,0}n_{\chi,0}$.

As we shall see, in order to fit the data, we require a scalar mass of the order of the Hubble scale today, $m_\phi \sim H_0$.
Such a light scalar raises a naturalness concern, since loops involving the dark matter field are expected to induce corrections to its mass far above the Hubble scale. Possible mechanisms for protecting the scalar mass include discrete symmetries that relate multiple copies of the dark matter field to each other~\cite{Delaunay:2026pnu,Delaunay:2026fse}. 
We leave an exploration of these possibilities for future work.

\subsection{Apparent dark-energy evolution}

Although the equation of state for each individual component always satisfies $w \geq -1$, an analysis that assumes $\rho_m \propto (1+z)^3$ would attribute the effect of the changing dark matter mass to an effective equation of state for dark energy that could cross $w= -1$. This is known as a phantom mirage~\cite{Das:2005yj}.

With the same expansion history $H(a)$, a reconstruction with standard dark matter subtracts $\rho_{\chi,0}\dmDilution$ in place of the actual $\rho_\chi$. We define the matter-density difference $\Delta\rho_\chi=\rho_\chi-\rho_{\chi,0}\dmDilution$. The inferred density and equation of state for dark energy become
\begin{equation}
\begin{aligned}
    \rho_{\rm eff} &= \rho_\Lambda+\rho_\phi+\Delta\rho_\chi,\\
    w_{\rm DE,eff}(z) &\equiv -1 + \frac{1}{3}\frac{d \ln \rho_{\rm eff}}{d \ln (1+z)} =  -1+\frac{\dot\phi^2+\Delta\rho_\chi}{\rho_{\rm eff}}.
\end{aligned}
\label{eq:reconstruct}
\end{equation}
When $m_\chi<m_{\chi,0}$, the conserved-matter subtraction gives $\Delta\rho_\chi<0$. If $-\Delta\rho_\chi>\dot\phi^2$, the reconstruction attributes the matter deficit to a dark-energy component with $w_{\rm DE,eff}<-1$ and an inferred density that grows with expansion. The scalar itself has $w_\phi=p_\phi/\rho_\phi\geq-1$ (Fig.~\ref{fig:mechanism}), since $\rho_\phi+p_\phi=\dot\phi^2\geq 0$.

After the scalar turns back, its kinetic term grows and the recovery of $m_\chi$ reduces the matter deficit. For the trajectory in Fig.~\ref{fig:mechanism}, $\dot\phi^2=-\Delta\rho_\chi$ at $z=\zPhantomEndDthreeLLight$ when $w_{\rm DE,eff}$ crosses $-1$. At lower redshifts the kinetic term dominates, so $w_{\rm DE,eff}>-1$ and $\rho_{\rm eff}$ decreases as the universe expands. Today $\Delta\rho_\chi=0$ by construction.

\section{Boltzmann hierarchy}
\label{sec:boltzmann}

We use conformal time $x^0=\eta$, defined by $dt=a\,d\eta$. In synchronous gauge this gives $g_{00}=a^2$, $g_{0i}=0$, and $g_{ij}=-a^2(\delta_{ij}+h_{ij})$, with spatial trace $h=\delta^{ij}h_{ij}$ \cite{Ma:1995ey}. We include an uncoupled cold dark matter spectator with physical density $\omega_{\rm cdm}=\omegaSpectator$ to fix the synchronous frame through $\theta_{\rm cdm}=0$.

\subsection{Coupled species}

We write $n_\chi=\bar n_\chi(1+\delta_\chi^n)$, where an overbar denotes the homogeneous background value. At comoving wavenumber $k$, the number density contrast $\delta_\chi^n$, the velocity divergence $\theta_\chi=ik_jv_\chi^j$, and the scalar perturbation $\delta\phi$ obey
\begin{equation}
\begin{aligned}
    (\delta_\chi^n)' &= -\theta_\chi-\tfrac12 h', \\
    \theta_\chi' &=
     -\left(\mathcal H+\frac{\bar m_\chi'}{\bar m_\chi}\right)\theta_\chi
     -k^2\frac{y\,\delta\phi}{\bar m_\chi}, \\
    \delta\phi'' &= -2\mathcal H\delta\phi'-(k^2+a^2m_\phi^2)\delta\phi \\
     &\quad+a^2y\bar n_\chi\delta_\chi^n-\tfrac12 h'\bar\phi' .
\end{aligned}
\label{eq:lrf_hierarchy}
\end{equation}
Primes in Eq.~\eqref{eq:lrf_hierarchy} denote $d/d\eta$, and $\mathcal H=a'/a$. Note that the same coupling that sources the homogeneous field now gives rise to an attractive force through spatial gradients of $\delta\phi$, as seen in the Euler equation for the evolution of $\theta_\chi$.

\subsection{Metric sources and initial conditions}

The linearized Einstein equations use the energy perturbation $\delta\rho_\chi=\bar\rho_\chi\delta_\chi^n-y\bar n_\chi\delta\phi$ and the momentum divergence $\bar\rho_\chi\theta_\chi$. The scalar contributes
\begin{equation}
\begin{aligned}
    \delta\rho_\phi &=
     \frac{\bar\phi'\delta\phi'}{a^2}+m_\phi^2\bar\phi\,\delta\phi, \\
    \delta p_\phi &=
     \frac{\bar\phi'\delta\phi'}{a^2}-m_\phi^2\bar\phi\,\delta\phi, \\
    (\bar\rho_\phi+\bar p_\phi)\theta_\phi &=
     \frac{k^2\bar\phi'\delta\phi}{a^2}.
\end{aligned}
\label{eq:lrf_stress}
\end{equation}
Both dark species have vanishing linear anisotropic stress, and $\delta p_\chi=0$. The baryons, photons, and neutrinos follow the standard Einstein--Boltzmann system \cite{Ma:1995ey,Blas:2011rf}.

We set initial conditions for each Fourier mode at an early time $\eta_i$ during radiation domination. Each mode starts at $a_i=a(\eta_i)$ with $k\eta_i\ll1$ and $m_\phi\ll H(a_i)$. The regular adiabatic initial conditions from Eq.~\eqref{eq:lrf_hierarchy}, including the leading correction from matter, are
\begin{equation}
\begin{aligned}
    \delta_{\chi,i}^n &= \tfrac34\delta_{\gamma,i}, \qquad \theta_{\chi,i}=0,\\
    \delta\phi'_i &\simeq \bar\phi'_i\,\delta_{\chi,i}^n,\\
    \delta\phi_i &\simeq \frac{\eta_i\delta\phi'_i}{3}
    \left(1+\frac{2\eta_i\mathcal H(a_i)\,\Omega_m(a_i)}
    {15\sqrt{\Omega_r(a_i)}}\right)\,.
\end{aligned}
\label{eq:lrf_adiabatic_ic}
\end{equation}
See Refs.~\cite{Archidiacono:2022iuu,Cyr-Racine:2010qdb}. Here $\Omega_r(a_i)$ includes the relativistic neutrinos.

\section{Data and fits}

\subsection{Data and likelihoods}\label{sec:data}

We use five data combinations to test whether the CMB and BAO data alone favor a dark force and how the fit depends on the supernova sample.

\textit{Pre-DESI (\dataset{1})}:
We combine the Planck 2018 TT, TE, and EE spectra and CMB lensing reconstruction~\cite{Planck:2019nip,Planck:2018lbu} with BAO measurements, as in Refs.~\cite{Buen-Abad:2022kgf,Buen-Abad:2023uva,Buen-Abad:2024tlb}. The BAO data come from 6dFGS, SDSS DR7 MGS, and eBOSS DR16~\cite{Beutler:2011hx,Ross:2014qpa,eBOSS:2020yzd}. We use the Planck TT and SimAll EE likelihoods at low $\ell$. The eBOSS measurements include luminous red galaxies, emission-line galaxies, quasars, and the Ly-$\alpha$ forest. We also include the Pantheon+ Type Ia supernovae~\cite{Brout:2022vxf} and sample their absolute magnitude.

\textit{Post-DESI(\dataset{2})}:
For the primary CMB, we use the Planck--ACT combination~\cite{AtacamaCosmologyTelescope:2025blo} with the foreground-marginalized ACT DR6 likelihood (ACT-lite). We retain the ACT TT, TE, and EE spectra over $600\leq\ell\leq4000$ and the Planck spectra at $\ell\leq1000$ in TT and $\ell\leq600$ in TE and EE. At low $\ell$, we use the Planck TT and Sroll2 EE likelihoods~\cite{Planck:2019nip,Pagano:2019tci}. We add the DESI DR2 BAO distances and their covariance~\cite{DESI:2025zgx}.

\textit{Adding lensing and supernovae (\dataset{3}--\dataset{5})}:
For \dataset{3}, we add the ACT DR6 and Planck PR4 CMB lensing reconstructions~\cite{ACT:2023dou,ACT:2023kun,Carron:2022eyg} and Pantheon+ to \dataset{2}, as in Ref.~\cite{Buen-Abad:2025bgd}. Keeping the CMB and BAO data fixed, we replace Pantheon+ with the Union3.1 distance moduli from UNITY1.8~\cite{Hoyt:2026fve,Rubin:2026qdt} for \dataset{4} and with DES-Dovekie~\cite{DES:2025sig} for \dataset{5}. For each of these three samples, we use the full covariance matrix and marginalize analytically over the supernova absolute magnitude.

\begin{table*}[!t]
\makeatletter
\let\@arstrut\@arstrut@org
\makeatother
\caption{ Best-fit $\chi^2$ contributions.
Each $\Delta\chi^2$ is relative to $\Lambda$CDM for the same dataset.
Totals use unrounded contributions and include the Planck calibration term for \dataset{2}--\dataset{5}.
For \dataset{1} we give only $\chi^2_{\rm tot}$ and $\Delta\chi^2$ because it uses Planck 2018 high-$\ell$ spectra and lensing, pre-DESI BAO, and Pantheon+.}
\label{tab:components}
\centering
\footnotesize
\setlength{\tabcolsep}{3.5pt}
\begin{tabular}{@{}ll*{10}{r}@{}}
\toprule
 & & & & \multicolumn{8}{c}{Likelihood contributions to $\chi^2$} \\
\cmidrule(lr){5-12}
Dataset & Model & $\chi^2_{\rm tot}$ & $\Delta\chi^2$ & ACT & Planck cut
        & Low-$\ell$ TT & Low-$\ell$ EE & ACT lens. & PR4 lens. & DESI DR2 & SN \\
\midrule
\dataset{1} & $\Lambda$CDM & \fitDoneCalLCDMChi & \textemdash{} & \textemdash{} & \textemdash{} & \textemdash{} & \textemdash{} & \textemdash{} & \textemdash{} & \textemdash{} & \textemdash{} \\
 & LRF & \fitDoneCalLightChi & \dchiDoneCalLight & \textemdash{} & \textemdash{} & \textemdash{} & \textemdash{} & \textemdash{} & \textemdash{} & \textemdash{} & \textemdash{} \\
 & $w_0w_a$ & \fitDoneCalWowaChi & \dchiDoneCalWowa & \textemdash{} & \textemdash{} & \textemdash{} & \textemdash{} & \textemdash{} & \textemdash{} & \textemdash{} & \textemdash{} \\
 & \lrfMassless & \fitDoneCalMasslessChi & \dchiDoneCalMassless & \textemdash{} & \textemdash{} & \textemdash{} & \textemdash{} & \textemdash{} & \textemdash{} & \textemdash{} & \textemdash{} \\
 & \uncoupledQuintessence & \fitDoneCalUncoupledChi & \dchiDoneCalUncoupled & \textemdash{} & \textemdash{} & \textemdash{} & \textemdash{} & \textemdash{} & \textemdash{} & \textemdash{} & \textemdash{} \\
\midrule
\dataset{2} & $\Lambda$CDM & \fitDtwoSLCDMChi & \textemdash{} & \fitDtwoSLCDMChiAct & \fitDtwoSLCDMChiPlanckCut & \fitDtwoSLCDMChiLowTT & \fitDtwoSLCDMChiLowEE & \textemdash{} & \textemdash{} & \fitDtwoSLCDMChiBao & \textemdash{} \\
 & LRF & \fitDtwoSLightChi & \dchiDtwoSLight & \fitDtwoSLightChiAct & \fitDtwoSLightChiPlanckCut & \fitDtwoSLightChiLowTT & \fitDtwoSLightChiLowEE & \textemdash{} & \textemdash{} & \fitDtwoSLightChiBao & \textemdash{} \\
 & $w_0w_a$ & \fitDtwoSWowaChi & \dchiDtwoSWowa & \fitDtwoSWowaChiAct & \fitDtwoSWowaChiPlanckCut & \fitDtwoSWowaChiLowTT & \fitDtwoSWowaChiLowEE & \textemdash{} & \textemdash{} & \fitDtwoSWowaChiBao & \textemdash{} \\
 & \lrfMassless & \fitDtwoSMasslessChi & \dchiDtwoSMassless
 & \fitDtwoSMasslessChiAct & \fitDtwoSMasslessChiPlanckCut
 & \fitDtwoSMasslessChiLowTT & \fitDtwoSMasslessChiLowEE
 & \textemdash{} & \textemdash{} & \fitDtwoSMasslessChiBao & \textemdash{} \\
 & \uncoupledQuintessence & \fitDtwoSUncoupledChi & \dchiDtwoSUncoupled
 & \fitDtwoSUncoupledChiAct & \fitDtwoSUncoupledChiPlanckCut & \fitDtwoSUncoupledChiLowTT & \fitDtwoSUncoupledChiLowEE
 & \textemdash{} & \textemdash{} & \fitDtwoSUncoupledChiBao & \textemdash{} \\
\midrule
\dataset{3} & $\Lambda$CDM & \fitDthreeLLCDMChi & \textemdash{} & \fitDthreeLLCDMChiAct & \fitDthreeLLCDMChiPlanckCut & \fitDthreeLLCDMChiLowTT & \fitDthreeLLCDMChiLowEE & \fitDthreeLLCDMChiActLens & \fitDthreeLLCDMChiPlanckLens & \fitDthreeLLCDMChiBao & \fitDthreeLLCDMChiSn \\
 & LRF & \fitDthreeLLightChi & \dchiDthreeLLight & \fitDthreeLLightChiAct & \fitDthreeLLightChiPlanckCut & \fitDthreeLLightChiLowTT & \fitDthreeLLightChiLowEE & \fitDthreeLLightChiActLens & \fitDthreeLLightChiPlanckLens & \fitDthreeLLightChiBao & \fitDthreeLLightChiSn \\
 & $w_0w_a$ & \fitDthreeLWowaChi & \dchiDthreeLWowa & \fitDthreeLWowaChiAct & \fitDthreeLWowaChiPlanckCut & \fitDthreeLWowaChiLowTT & \fitDthreeLWowaChiLowEE & \fitDthreeLWowaChiActLens & \fitDthreeLWowaChiPlanckLens & \fitDthreeLWowaChiBao & \fitDthreeLWowaChiSn \\
 & \lrfMassless & \fitDthreeLMasslessChi & \dchiDthreeLMassless & \fitDthreeLMasslessChiAct & \fitDthreeLMasslessChiPlanckCut & \fitDthreeLMasslessChiLowTT & \fitDthreeLMasslessChiLowEE & \fitDthreeLMasslessChiActLens & \fitDthreeLMasslessChiPlanckLens & \fitDthreeLMasslessChiBao & \fitDthreeLMasslessChiSn \\
 & \uncoupledQuintessence & \fitDthreeLUncoupledChi & \dchiDthreeLUncoupled
 & \fitDthreeLUncoupledChiAct & \fitDthreeLUncoupledChiPlanckCut & \fitDthreeLUncoupledChiLowTT & \fitDthreeLUncoupledChiLowEE
 & \fitDthreeLUncoupledChiActLens & \fitDthreeLUncoupledChiPlanckLens & \fitDthreeLUncoupledChiBao & \fitDthreeLUncoupledChiSn \\
\midrule
\dataset{4} & $\Lambda$CDM & \fitDfourRLCDMChi & \textemdash{} & \fitDfourRLCDMChiAct & \fitDfourRLCDMChiPlanckCut & \fitDfourRLCDMChiLowTT & \fitDfourRLCDMChiLowEE & \fitDfourRLCDMChiActLens & \fitDfourRLCDMChiPlanckLens & \fitDfourRLCDMChiBao & \fitDfourRLCDMChiSn \\
 & LRF & \fitDfourRLightChi & \dchiDfourRLight & \fitDfourRLightChiAct & \fitDfourRLightChiPlanckCut & \fitDfourRLightChiLowTT & \fitDfourRLightChiLowEE & \fitDfourRLightChiActLens & \fitDfourRLightChiPlanckLens & \fitDfourRLightChiBao & \fitDfourRLightChiSn \\
 & $w_0w_a$ & \fitDfourRWowaChi & \dchiDfourRWowa & \fitDfourRWowaChiAct & \fitDfourRWowaChiPlanckCut & \fitDfourRWowaChiLowTT & \fitDfourRWowaChiLowEE & \fitDfourRWowaChiActLens & \fitDfourRWowaChiPlanckLens & \fitDfourRWowaChiBao & \fitDfourRWowaChiSn \\
 & \lrfMassless & \fitDfourRMasslessChi & \dchiDfourRMassless
 & \fitDfourRMasslessChiAct & \fitDfourRMasslessChiPlanckCut & \fitDfourRMasslessChiLowTT & \fitDfourRMasslessChiLowEE
 & \fitDfourRMasslessChiActLens & \fitDfourRMasslessChiPlanckLens & \fitDfourRMasslessChiBao & \fitDfourRMasslessChiSn \\
 & \uncoupledQuintessence & \fitDfourRUncoupledChi & \dchiDfourRUncoupled
 & \fitDfourRUncoupledChiAct & \fitDfourRUncoupledChiPlanckCut & \fitDfourRUncoupledChiLowTT & \fitDfourRUncoupledChiLowEE
 & \fitDfourRUncoupledChiActLens & \fitDfourRUncoupledChiPlanckLens & \fitDfourRUncoupledChiBao & \fitDfourRUncoupledChiSn \\
\midrule
\dataset{5} & $\Lambda$CDM & \fitDfiveRLCDMChi & \textemdash{} & \fitDfiveRLCDMChiAct & \fitDfiveRLCDMChiPlanckCut & \fitDfiveRLCDMChiLowTT & \fitDfiveRLCDMChiLowEE & \fitDfiveRLCDMChiActLens & \fitDfiveRLCDMChiPlanckLens & \fitDfiveRLCDMChiBao & \fitDfiveRLCDMChiSn \\
 & LRF & \fitDfiveRLightChi & \dchiDfiveRLight & \fitDfiveRLightChiAct & \fitDfiveRLightChiPlanckCut & \fitDfiveRLightChiLowTT & \fitDfiveRLightChiLowEE & \fitDfiveRLightChiActLens & \fitDfiveRLightChiPlanckLens & \fitDfiveRLightChiBao & \fitDfiveRLightChiSn \\
 & $w_0w_a$ & \fitDfiveRWowaChi & \dchiDfiveRWowa & \fitDfiveRWowaChiAct & \fitDfiveRWowaChiPlanckCut & \fitDfiveRWowaChiLowTT & \fitDfiveRWowaChiLowEE & \fitDfiveRWowaChiActLens & \fitDfiveRWowaChiPlanckLens & \fitDfiveRWowaChiBao & \fitDfiveRWowaChiSn \\
 & \lrfMassless & \fitDfiveRMasslessChi & \dchiDfiveRMassless
 & \fitDfiveRMasslessChiAct & \fitDfiveRMasslessChiPlanckCut & \fitDfiveRMasslessChiLowTT & \fitDfiveRMasslessChiLowEE
 & \fitDfiveRMasslessChiActLens & \fitDfiveRMasslessChiPlanckLens & \fitDfiveRMasslessChiBao & \fitDfiveRMasslessChiSn \\
 & \uncoupledQuintessence & \fitDfiveRUncoupledChi & \dchiDfiveRUncoupled
 & \fitDfiveRUncoupledChiAct & \fitDfiveRUncoupledChiPlanckCut & \fitDfiveRUncoupledChiLowTT & \fitDfiveRUncoupledChiLowEE
 & \fitDfiveRUncoupledChiActLens & \fitDfiveRUncoupledChiPlanckLens & \fitDfiveRUncoupledChiBao & \fitDfiveRUncoupledChiSn \\
\bottomrule
\end{tabular}
\end{table*}

\subsection{Fitting procedure}

We compare the LRF model with $\Lambda$CDM and with the $w_0w_a$ model, $w(a)=w_0+(1-a)w_a$~\cite{Linder:2002et}. In the latter model, we follow Ref.~\cite{Fang:2008sn} to evolve dark energy perturbations through $w=-1$.

We also separately fit the infinite range ($m_\phi=0$) dark force model (\lrfMassless{})  and an ultralight free ($y=0$) scalar (\uncoupledQuintessence{}) for comparison. For \uncoupledQuintessence{}, a field initially at rest at $\phi=0$ would remain there and reproduce $\Lambda$CDM. Therefore, in this case, we include the initial misalignment $\phi_i$ as a new parameter.

We compute the CMB spectra and cosmological distances with CLASS~\cite{Blas:2011rf}, which we modified to solve the coupled background and linear perturbation equations for $\chi$ and $\phi$. For CMB lensing, we use Halofit to model the nonlinear matter power spectrum. We use Cobaya~\cite{Torrado:2020dgo} to sample the posterior distributions with the Metropolis--Hastings algorithm. Our convergence target for the Gelman--Rubin statistic is $R-1<0.02$.

For $\beta\lesssim10^{-3}$, the LRF model is indistinguishable from \lcdm\ and the likelihood is flat in $m_\phi$, whereas for larger $\beta$ it is sharply peaked in $m_\phi$, as we show in our results. The \lcdm-like region therefore carries a large prior volume, which both dominates the marginalized posterior despite its worse $\chi^2$ and hampers mixing between the two regions. Since we are interested in the regime where the force is non-negligible, we adopt flat priors $\beta\in[10^{-3},10^{2}]$ and $m_\phi/H_0\in[0.01,\lightPosteriorMassMax]$. The resulting posteriors should be read as conditional on this regime, while the best-fit $\Delta\chi^2$ relative to \lcdm\ is unaffected. For \uncoupledQuintessence{}, we fix $\dot\phi_i=0$ and use the nominal scan ranges $\phi_i/\MPl\in[0.01,3]$ and $m_\phi/H_0\in[0.05,5]$.

We use the Cobaya minimizer and PROSPECT~\cite{Holm:2023uwa} to identify candidate best fits. For each model and dataset, we retain the fit with the lowest $\chi^2$. We quote $\Delta\chi^2$ relative to $\Lambda$CDM for the same dataset unless otherwise stated.

In all models, we denote the present-day cold dark matter density by $\omega_{\chi,0}\equiv h^2\Omega_{\chi,0}=h^2\rho_{\chi,0}/(3\MPl^2H_0^2)$, and define the total matter density as $\Omega_m=\Omega_b+\Omega_{\chi,0}+\Omega_\nu$. Accordingly, $\sigma_8$ is computed from the linear density field of baryons, dark matter, and massive neutrinos at $z=0$, and $S_8\equiv\sigma_8\sqrt{\Omega_m/0.3}$. The scalar affects the growth of structure, but its own density and perturbation are excluded from $\Omega_m$ and $\sigma_8$, since the scalar has yet to enter the regime of rapid oscillations in which it behaves as pressureless matter.

\subsection{Results}

Table~\ref{tab:components} summarizes the best-fit $\chi^2$ values and their breakdown by likelihood. The LRF model improves on $\Lambda$CDM for all four data combinations \dataset{2}--\dataset{5}. With Pantheon+ (\dataset{3}), the improvement is essentially identical to that obtained with $w_0w_a$, while for Union3.1 (\dataset{4}) and DES-Dovekie (\dataset{5}), the corresponding differences $\chi^2_{\rm LRF}-\chi^2_{w_0w_a}$ are $\dchiDfourRLightWowa$ and $\dchiDfiveRLightWowa$, respectively. Despite the differences between the SN samples, all three fits favor remarkably similar values of the scalar mass and coupling, $m_\phi\simeq2.1H_0$ and $\beta\simeq4\times10^{-3}$ (Table~\ref{tab:fits}), corresponding to a force with a range of about $\rangeDthreeLGpc\,\mathrm{Gpc}$ and a strength at the per mille level relative to gravity.

\begin{table*}[!t]
\makeatletter
\let\@arstrut\@arstrut@org
\makeatother
\caption{Best-fit parameters for \dataset{2}--\dataset{5}.
The controls \lrfMassless{} and
\uncoupledQuintessence{} fix $m_\phi=0$ and $\beta=0$, respectively.
For \uncoupledQuintessence{}, \dataset{2} leaves $m_\phi$ and $\phi_i$ unconstrained.}
\label{tab:fits}
\centering
\small
\setlength{\tabcolsep}{4pt}
\begin{tabular}{@{}l*{10}{r}@{}}
\toprule
 & \multicolumn{5}{c}{\dataset{2} (CMB+BAO)} & \multicolumn{5}{c}{\dataset{3} (Pantheon+)} \\
\cmidrule(lr){2-6}\cmidrule(lr){7-11}
Parameter
 & $\Lambda$CDM & LRF & $w_0w_a$ & \lrfMassless & \uncoupledQuintessence
 & $\Lambda$CDM & LRF & $w_0w_a$ & \lrfMassless & \uncoupledQuintessence \\
\midrule
$100\theta_s$
 & \fitDtwoSLCDMTheta & \fitDtwoSLightTheta & \fitDtwoSWowaTheta & \fitDtwoSMasslessTheta & \fitDtwoSUncoupledTheta
 & \fitDthreeLLCDMTheta & \fitDthreeLLightTheta & \fitDthreeLWowaTheta & \fitDthreeLMasslessTheta & \fitDthreeLUncoupledTheta \\
$\omega_b$
 & \fitDtwoSLCDMBaryon & \fitDtwoSLightBaryon & \fitDtwoSWowaBaryon & \fitDtwoSMasslessBaryon & \fitDtwoSUncoupledBaryon
 & \fitDthreeLLCDMBaryon & \fitDthreeLLightBaryon & \fitDthreeLWowaBaryon & \fitDthreeLMasslessBaryon & \fitDthreeLUncoupledBaryon \\
$\omega_{\chi,0}$
 & \fitDtwoSLCDMDarkMatter & \fitDtwoSLightDarkMatterToday & \fitDtwoSWowaDarkMatter & \fitDtwoSMasslessDarkMatterToday & \fitDtwoSUncoupledDarkMatter
 & \fitDthreeLLCDMDarkMatter & \fitDthreeLLightDarkMatterToday & \fitDthreeLWowaDarkMatter & \fitDthreeLMasslessDarkMatterToday & \fitDthreeLUncoupledDarkMatter \\
$\ln(10^{10}A_s)$
 & \fitDtwoSLCDMLogA & \fitDtwoSLightLogA & \fitDtwoSWowaLogA & \fitDtwoSMasslessLogA & \fitDtwoSUncoupledLogA
 & \fitDthreeLLCDMLogA & \fitDthreeLLightLogA & \fitDthreeLWowaLogA & \fitDthreeLMasslessLogA & \fitDthreeLUncoupledLogA \\
$n_s$
 & \fitDtwoSLCDMTilt & \fitDtwoSLightTilt & \fitDtwoSWowaTilt & \fitDtwoSMasslessTilt & \fitDtwoSUncoupledTilt
 & \fitDthreeLLCDMTilt & \fitDthreeLLightTilt & \fitDthreeLWowaTilt & \fitDthreeLMasslessTilt & \fitDthreeLUncoupledTilt \\
$\tau_{\rm reio}$
 & \fitDtwoSLCDMTau & \fitDtwoSLightTau & \fitDtwoSWowaTau & \fitDtwoSMasslessTau & \fitDtwoSUncoupledTau
 & \fitDthreeLLCDMTau & \fitDthreeLLightTau & \fitDthreeLWowaTau & \fitDthreeLMasslessTau & \fitDthreeLUncoupledTau \\
\addlinespace
$10^3\beta$
 & \textemdash{} & \fitDtwoSLightBetaScaled & \textemdash{} & \fitDtwoSMasslessBetaScaled & \fitUncoupledBetaScaled
 & \textemdash{} & \fitDthreeLLightBetaScaled & \textemdash{} & \fitDthreeLMasslessBetaScaled & \fitUncoupledBetaScaled \\
$m_\phi/H_0$
 & \textemdash{} & \fitDtwoSLightMass & \textemdash{} & \fitMasslessMass & \fitDtwoSUncoupledMass
 & \textemdash{} & \fitDthreeLLightMass & \textemdash{} & \fitMasslessMass & \fitDthreeLUncoupledMass \\
$\phi_i/M_{\rm Pl}$
 & \textemdash{} & \textemdash{} & \textemdash{} & \textemdash{} & \fitDtwoSUncoupledPhiIni
 & \textemdash{} & \textemdash{} & \textemdash{} & \textemdash{} & \fitDthreeLUncoupledPhiIni \\
$w_0$
 & \textemdash{} & \textemdash{} & \fitDtwoSWowaWzero & \textemdash{} & \textemdash{}
 & \textemdash{} & \textemdash{} & \fitDthreeLWowaWzero & \textemdash{} & \textemdash{} \\
$w_a$
 & \textemdash{} & \textemdash{} & \fitDtwoSWowaWa & \textemdash{} & \textemdash{}
 & \textemdash{} & \textemdash{} & \fitDthreeLWowaWa & \textemdash{} & \textemdash{} \\
\addlinespace
$H_0$ [km\,s$^{-1}$\,Mpc$^{-1}$]
 & \fitDtwoSLCDMHubble & \fitDtwoSLightHubble & \fitDtwoSWowaHubble & \fitDtwoSMasslessHubble & \fitDtwoSUncoupledHubble
 & \fitDthreeLLCDMHubble & \fitDthreeLLightHubble & \fitDthreeLWowaHubble & \HzerobfDthreeLMassless & \fitDthreeLUncoupledHubble \\
$\sigma_8$
 & \fitDtwoSLCDMSigmaEightComb & \fitDtwoSLightSigmaEightComb & \fitDtwoSWowaSigmaEightComb & \fitDtwoSMasslessSigmaEightComb & \fitDtwoSUncoupledSigmaEight
 & \fitDthreeLLCDMSigmaEightComb & \fitDthreeLLightSigmaEightComb & \fitDthreeLWowaSigmaEightComb & \fitDthreeLMasslessSigmaEightComb & \fitDthreeLUncoupledSigmaEight \\
$S_8$
 & \fitDtwoSLCDMSeightComb & \fitDtwoSLightSeightComb & \fitDtwoSWowaSeightComb & \fitDtwoSMasslessSeightComb & \fitDtwoSUncoupledSeight
 & \fitDthreeLLCDMSeightComb & \fitDthreeLLightSeightComb & \fitDthreeLWowaSeightComb & \fitDthreeLMasslessSeightComb & \fitDthreeLUncoupledSeight \\
\bottomrule
\end{tabular}
\par\medskip
\begin{tabular}{@{}l*{10}{r}@{}}
\toprule
 & \multicolumn{5}{c}{\dataset{4} (Union3.1)} & \multicolumn{5}{c}{\dataset{5} (DES-Dovekie)} \\
\cmidrule(lr){2-6}\cmidrule(lr){7-11}
Parameter
 & $\Lambda$CDM & LRF & $w_0w_a$ & \lrfMassless & \uncoupledQuintessence
 & $\Lambda$CDM & LRF & $w_0w_a$ & \lrfMassless & \uncoupledQuintessence \\
\midrule
$100\theta_s$
 & \fitDfourRLCDMTheta & \fitDfourRLightTheta & \fitDfourRWowaTheta & \fitDfourRMasslessTheta & \fitDfourRUncoupledTheta
 & \fitDfiveRLCDMTheta & \fitDfiveRLightTheta & \fitDfiveRWowaTheta & \fitDfiveRMasslessTheta & \fitDfiveRUncoupledTheta \\
$\omega_b$
 & \fitDfourRLCDMBaryon & \fitDfourRLightBaryon & \fitDfourRWowaBaryon & \fitDfourRMasslessBaryon & \fitDfourRUncoupledBaryon
 & \fitDfiveRLCDMBaryon & \fitDfiveRLightBaryon & \fitDfiveRWowaBaryon & \fitDfiveRMasslessBaryon & \fitDfiveRUncoupledBaryon \\
$\omega_{\chi,0}$
 & \fitDfourRLCDMDarkMatter & \fitDfourRLightDarkMatterToday & \fitDfourRWowaDarkMatter & \fitDfourRMasslessDarkMatterToday & \fitDfourRUncoupledDarkMatter
 & \fitDfiveRLCDMDarkMatter & \fitDfiveRLightDarkMatterToday & \fitDfiveRWowaDarkMatter & \fitDfiveRMasslessDarkMatterToday & \fitDfiveRUncoupledDarkMatter \\
$\ln(10^{10}A_s)$
 & \fitDfourRLCDMLogA & \fitDfourRLightLogA & \fitDfourRWowaLogA & \fitDfourRMasslessLogA & \fitDfourRUncoupledLogA
 & \fitDfiveRLCDMLogA & \fitDfiveRLightLogA & \fitDfiveRWowaLogA & \fitDfiveRMasslessLogA & \fitDfiveRUncoupledLogA \\
$n_s$
 & \fitDfourRLCDMTilt & \fitDfourRLightTilt & \fitDfourRWowaTilt & \fitDfourRMasslessTilt & \fitDfourRUncoupledTilt
 & \fitDfiveRLCDMTilt & \fitDfiveRLightTilt & \fitDfiveRWowaTilt & \fitDfiveRMasslessTilt & \fitDfiveRUncoupledTilt \\
$\tau_{\rm reio}$
 & \fitDfourRLCDMTau & \fitDfourRLightTau & \fitDfourRWowaTau & \fitDfourRMasslessTau & \fitDfourRUncoupledTau
 & \fitDfiveRLCDMTau & \fitDfiveRLightTau & \fitDfiveRWowaTau & \fitDfiveRMasslessTau & \fitDfiveRUncoupledTau \\
\addlinespace
$10^3\beta$
 & \textemdash{} & \fitDfourRLightBetaScaled & \textemdash{} & \fitDfourRMasslessBetaScaled & \fitUncoupledBetaScaled
 & \textemdash{} & \fitDfiveRLightBetaScaled & \textemdash{} & \fitDfiveRMasslessBetaScaled & \fitUncoupledBetaScaled \\
$m_\phi/H_0$
 & \textemdash{} & \fitDfourRLightMass & \textemdash{} & \fitMasslessMass & \fitDfourRUncoupledMass
 & \textemdash{} & \fitDfiveRLightMass & \textemdash{} & \fitMasslessMass & \fitDfiveRUncoupledMass \\
$\phi_i/M_{\rm Pl}$
 & \textemdash{} & \textemdash{} & \textemdash{} & \textemdash{} & \fitDfourRUncoupledPhiIni
 & \textemdash{} & \textemdash{} & \textemdash{} & \textemdash{} & \fitDfiveRUncoupledPhiIni \\
$w_0$
 & \textemdash{} & \textemdash{} & \fitDfourRWowaWzero & \textemdash{} & \textemdash{}
 & \textemdash{} & \textemdash{} & \fitDfiveRWowaWzero & \textemdash{} & \textemdash{} \\
$w_a$
 & \textemdash{} & \textemdash{} & \fitDfourRWowaWa & \textemdash{} & \textemdash{}
 & \textemdash{} & \textemdash{} & \fitDfiveRWowaWa & \textemdash{} & \textemdash{} \\
\addlinespace
$H_0$ [km\,s$^{-1}$\,Mpc$^{-1}$]
 & \fitDfourRLCDMHubble & \fitDfourRLightHubble & \fitDfourRWowaHubble & \fitDfourRMasslessHubble & \fitDfourRUncoupledHubble
 & \fitDfiveRLCDMHubble & \fitDfiveRLightHubble & \fitDfiveRWowaHubble & \fitDfiveRMasslessHubble & \fitDfiveRUncoupledHubble \\
$\sigma_8$
 & \fitDfourRLCDMSigmaEightComb & \fitDfourRLightSigmaEightComb & \fitDfourRWowaSigmaEightComb & \fitDfourRMasslessSigmaEightComb & \fitDfourRUncoupledSigmaEight
 & \fitDfiveRLCDMSigmaEightComb & \fitDfiveRLightSigmaEightComb & \fitDfiveRWowaSigmaEightComb & \fitDfiveRMasslessSigmaEightComb & \fitDfiveRUncoupledSigmaEight \\
$S_8$
 & \fitDfourRLCDMSeightComb & \fitDfourRLightSeightComb & \fitDfourRWowaSeightComb & \fitDfourRMasslessSeightComb & \fitDfourRUncoupledSeight
 & \fitDfiveRLCDMSeightComb & \fitDfiveRLightSeightComb & \fitDfiveRWowaSeightComb & \fitDfiveRMasslessSeightComb & \fitDfiveRUncoupledSeight \\
\bottomrule
\end{tabular}
\end{table*}

\begin{figure*}[t]
    \centering
    \includegraphics[width=\linewidth]{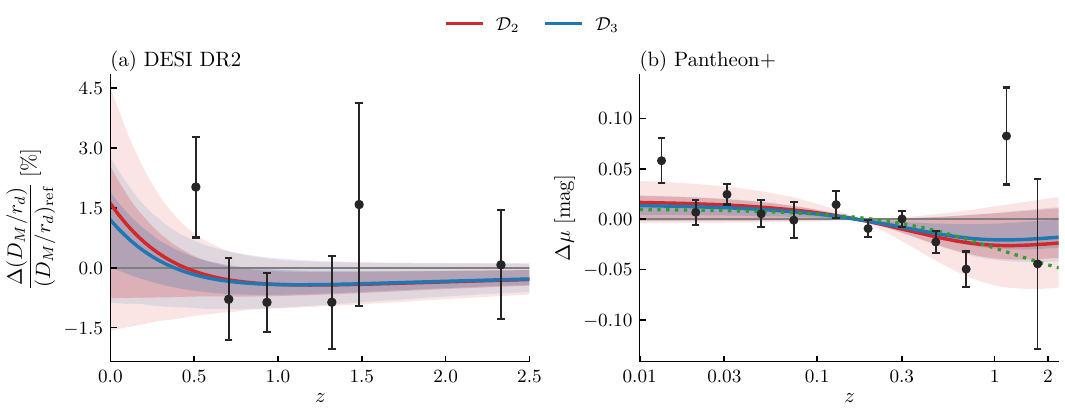}
    \caption{Distance residuals relative to the \dataset{2} $\Lambda$CDM best fit. Red and blue curves show the LRF best fits with $1\sigma$ and $2\sigma$ bands.
    (a) Residuals in $D_M/r_d$, where $D_M$ is the transverse comoving distance and $r_d$ is the comoving sound horizon that sets the BAO scale. Circles show the DESI DR2 measurements.
    (b) Binned Pantheon+ distance moduli with diagonal errors and a separate magnitude offset for each curve. The flat $\Lambda$CDM fit to Pantheon+ alone (green dotted) appears only in (b) since supernovae do not fix $H_0r_d$.}
\label{fig:expansion_residuals}
\end{figure*}

When SN data are removed, the LRF model still improves the fit to CMB and BAO data (\dataset{2}), with $\Delta\chi^2=\dchiDtwoSLight$. This is smaller than the improvement obtained from $w_0w_a$ ($\Delta\chi^2=\dchiDtwoSWowa$), but larger than that of either the infinite-range or the uncoupled ultralight scalar model. Most of this improvement comes from the matter era, as shown by the evolution of the dark matter mass in Fig.~\ref{fig:mechanism}(a). 
The dark matter density drives the field away from its vacuum minimum, and the logarithmic growth implied by Eq.~\eqref{eq:sourced} lets a force at the per mille level relative to gravity reduce the dark matter mass by about $2\%$ by the time the field turns around. This lowers the matter density between recombination and $z\sim2$, as favored by the combination of CMB and high-redshift BAO measurements. The resulting changes in the BAO distances are shown in Fig.~\ref{fig:expansion_residuals}(a). This mechanism is shared by the infinite-range model. Setting $m_\phi=0$ increases $\chi^2$ by $\dchiDtwoSMasslessLight$, almost entirely through DESI BAO ($\dchiDtwoSMasslessLightBao$, Table~\ref{tab:components}). Most of this penalty comes from the redshift bins $z=0.51$ and $0.71$ (Table~\ref{tab:bao_bins}).
We associate this with the turnaround of the field at $z\sim1$--$2$, after which the dark matter mass grows again, suggesting a mild preference for non-monotonic evolution even without SN data. By contrast, the pre-DESI data (\dataset{1}) show no preference for the dark force, with $\Delta\chi^2=\dchiDoneCalLight$ (Table~\ref{tab:components}).

\begin{table}[tb]
\newcommand{\baoBGSHubble}{0.55}
\newcommand{\baoBGSOffset}{0.30}
\newcommand{\baoBGSPull}{0.03}
\newcommand{\baoBGSPullThreeAbs}{0.09}
\newcommand{\baoCorrMin}{-0.49}
\newcommand{\baoCorrMax}{-0.35}
\makeatletter
\let\@arstrut\@arstrut@org
\makeatother
\caption{DESI DR2 BAO $\chi^2$ by redshift bin at the joint best
fits for \dataset{2} and \dataset{3}. Here
$\Delta\chi^2=\chi^2(\mathrm{LRF})-\chi^2(\lrfMassless)$.}
\label{tab:bao_bins}
\centering
\small
\setlength{\tabcolsep}{2.5pt}
\begin{tabular*}{\columnwidth}{@{\extracolsep{\fill}}lrrrrrrr@{}}
\toprule
 & & \multicolumn{3}{c}{\dataset{2}} & \multicolumn{3}{c}{\dataset{3}} \\
\cmidrule(lr){3-5}\cmidrule(lr){6-8}
Tracer & $z_{\rm eff}$ & LRF & \lrfMassless & $\Delta\chi^2$
 & LRF & \lrfMassless & $\Delta\chi^2$ \\
\midrule
BGS & \baoZBGS &
    \baoDtwoSLightBGS & \baoDtwoSMasslessBGS & \baoDtwoSDiffBGS &
    \baoDthreeLLightBGS & \baoDthreeLMasslessBGS & \baoDthreeLDiffBGS \\
LRG1 & \baoZLRGone &
    \baoDtwoSLightLRGone & \baoDtwoSMasslessLRGone & \baoDtwoSDiffLRGone &
    \baoDthreeLLightLRGone & \baoDthreeLMasslessLRGone & \baoDthreeLDiffLRGone \\
LRG2 & \baoZLRGtwo &
    \baoDtwoSLightLRGtwo & \baoDtwoSMasslessLRGtwo & \baoDtwoSDiffLRGtwo &
    \baoDthreeLLightLRGtwo & \baoDthreeLMasslessLRGtwo & \baoDthreeLDiffLRGtwo \\
LRG3+ELG1 & \baoZLRGthreeELGone &
    \baoDtwoSLightLRGthreeELGone & \baoDtwoSMasslessLRGthreeELGone & \baoDtwoSDiffLRGthreeELGone &
    \baoDthreeLLightLRGthreeELGone & \baoDthreeLMasslessLRGthreeELGone & \baoDthreeLDiffLRGthreeELGone \\
ELG2 & \baoZELGtwo &
    \baoDtwoSLightELGtwo & \baoDtwoSMasslessELGtwo & \baoDtwoSDiffELGtwo &
    \baoDthreeLLightELGtwo & \baoDthreeLMasslessELGtwo & \baoDthreeLDiffELGtwo \\
QSO & \baoZQSO &
    \baoDtwoSLightQSO & \baoDtwoSMasslessQSO & \baoDtwoSDiffQSO &
    \baoDthreeLLightQSO & \baoDthreeLMasslessQSO & \baoDthreeLDiffQSO \\
Ly$\alpha$ & \baoZLya &
    \baoDtwoSLightLya & \baoDtwoSMasslessLya & \baoDtwoSDiffLya &
    \baoDthreeLLightLya & \baoDthreeLMasslessLya & \baoDthreeLDiffLya \\
\midrule
Total &  &
    \baoDtwoSLightTotal & \baoDtwoSMasslessTotal & \baoDtwoSDiffTotal &
    \baoDthreeLLightTotal & \baoDthreeLMasslessTotal & \baoDthreeLDiffTotal \\
\bottomrule
\end{tabular*}
\end{table}

The improvement from a finite scalar mass becomes much clearer once the SN data are included. As the dark matter density dilutes and $H$ approaches $m_\phi$, the quadratic potential pulls the field back toward its minimum. At the \dataset{3} best fit, the dark matter mass reaches a minimum at $z=\zTurnDthreeLLight$, after which it increases. The displacement of the field results in a sizable potential energy density, with the scalar contributing nearly $10\%$ of the present-day critical density. As the dark matter mass recovers and the kinetic energy of the scalar grows, the effective dark energy equation of state in Eq.~\eqref{eq:reconstruct} crosses from $w_{\rm DE,eff}<-1$ to $w_{\rm DE,eff}>-1$ at $z=\zPhantomEndDthreeLLight$ (Fig.~\ref{fig:mechanism}(b)). This changes the expansion history in the redshift range to which the SN measurements are most sensitive (Fig.~\ref{fig:expansion_residuals}(b)).

In the massless limit, the dark matter mass continues to decrease and this turnaround is absent. On \dataset{3}, the resulting penalty of $\dchiDthreeLMasslessLight$ in $\chi^2$ relative to the LRF model is dominated by Pantheon+ ($\dchiDthreeLMasslessLightSn$), with a further $\dchiDthreeLMasslessLightBao$ from DESI BAO. The SN data likewise account for the largest contribution to this penalty on \dataset{4} and \dataset{5}.\\

\textit{The role of the dark matter--scalar coupling.} Since a massive scalar can modify the late-time expansion even in the absence of a coupling to dark matter, it is natural to ask how much of the improvement can be attributed to the scalar potential alone. We address this question by fitting an ultralight free scalar $(y = 0, m_\phi \neq 0)$ with the same quadratic potential and a free initial displacement. In this case, the dark matter density retains its standard $a^{-3}$ evolution.

For CMB and BAO alone (\dataset{2}), the best-fit free scalar remains nearly frozen and gives a fit essentially identical to $\Lambda$CDM. Adding Pantheon+ and CMB lensing (\dataset{3}) gives $\Delta\chi^2=\dchiDthreeLUncoupled$, with the improvement coming from Pantheon+ ($\Delta\chi^2=\dchiDthreeLUncoupledSn$). The same pattern holds for Union3.1 and DES-Dovekie. Across \dataset{2}--\dataset{5}, most of the improvement of the LRF model over \uncoupledQuintessence{} comes from DESI BAO and the ACT spectra (Table~\ref{tab:components}). Thus, a free scalar recovers much of the improvement in the SN data but very little in the BAO and ACT data. Comparable improvements in the fit from an ultralight free scalar have been found in Ref.~\cite{Cline:2025sbt}, and cosmological fits of axion dark energy also favor masses of order $H_0$~\cite{Urena-Lopez:2025rad}. We see that the superior fit of the LRF model to the BAO and ACT data relies on the coupling to dark matter, which allows the mass of $\chi$ to decrease after recombination. Our comparison is restricted to the simplest ultralight scalar, with only a quadratic potential. There has been considerable recent activity on more general ultralight scalar models that address the DESI anomaly without a coupling to dark matter, for example,   Refs.~\cite{Tada:2024znt,Berghaus:2024kra,Shlivko:2024llw,Bhattacharya:2024hep,Ramadan:2024kmn,Wolf:2024eph,Notari:2024zmi,Gialamas:2025pwv,Shajib:2025tpd,Chatrchyan:2026ktj}.

\textit{Growth of structure and CMB lensing.} The same interaction that lowers the dark matter density during matter domination also enhances its clustering. Overdensities source a perturbation $\delta\phi$, whose gradient gives rise to an attractive force between dark matter particles. In addition, the varying mass induces a velocity-dependent acceleration $-(\dot m_\chi/m_\chi)\mathbf{v}$, which enhances growth while $m_\chi$ decreases and acts as a drag after the turnaround, whereas the attractive force persists throughout. On subhorizon scales, the dark matter density perturbation sourcing the gravitational potentials is approximately $\delta\rho_\chi\simeq\bar\rho_\chi\delta_\chi^n$. The enhanced growth of the number density contrast therefore partially compensates for the reduction in the background dark matter density. For a massless mediator, these effects cancel at leading order in the gravitational potentials during matter domination, providing a mechanism to decrease the dark matter density during most of matter domination faster than in \lcdm without reducing the CMB lensing power spectrum~\cite{Bottaro:2024pcb,Costa:2025kwt}. This is important since the measured lensing amplitude already lies slightly above the $\Lambda$CDM expectation~{\cite{Carron:2022eyg,ACT:2023dou,ACT:2023kun}.

As can be seen in Fig.~\ref{fig:lensing_residuals}, this mechanism survives for $m_\phi\simeq2H_0$. For the \dataset{3} best fits, both the LRF model and its massless limit enhance the lensing power by about \lensDthreeCoupledEnhancement\% at high multipoles, well within bandpower uncertainties of \lensBandpowerFractionalErrors\%. The reason is that the lensing kernel, which peaks near $z\simeq2$~\cite{ACT:2023kun}, is weighted mostly toward redshifts before the turnaround. There $H>m_\phi$, so the massless cancellation still holds approximately, while after the turnaround the dark matter mass changes by less than a percent. A mediator mass $m_\phi\gtrsim H_0$ therefore need not tighten constraints relative to the massless case. Accordingly, the LRF best fit changes $\chi^2$ relative to $\Lambda$CDM by only $\dchiDthreeLLightActLens$ (ACT) and $\dchiDthreeLLightPlanckLens$ (Planck PR4), and the preference for the dark force comes from the expansion history.

\begin{figure}[tb]
    \centering
    \includegraphics[width=\linewidth]{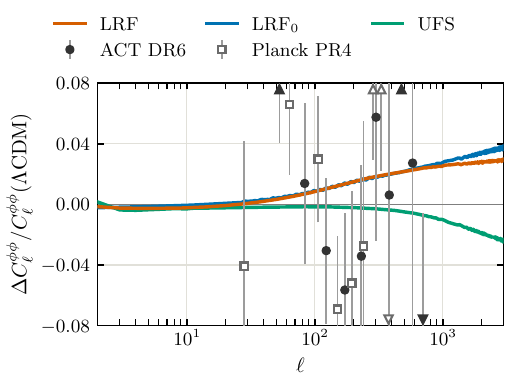}
    \caption{Lensing-power residuals plotted against multipole $\ell$ on \dataset{3} relative to the $\Lambda$CDM best fit. The curves show the LRF, \lrfMassless{}, and \uncoupledQuintessence{} best fits. The ACT DR6 and Planck PR4 measurements are shown relative to the predicted bandpowers at the $\Lambda$CDM best fit. Triangles mark off-scale bandpower centers.}
    \label{fig:lensing_residuals}
\end{figure}

\begin{figure}[tb]
    \centering
    \includegraphics[width=\linewidth]{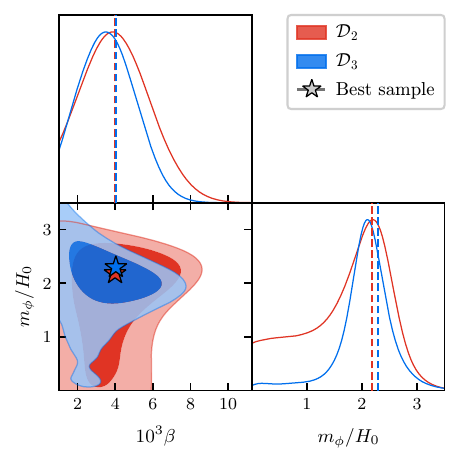}
    \caption{LRF posteriors of $10^3\beta$ and $m_\phi/H_0$ for \dataset{2} and \dataset{3}. The diagonal panels show the one-dimensional marginals. Filled contours enclose \posteriorInnerLevel\ and \posteriorOuterLevel\ of the joint densities. Stars and dashed lines mark the lowest $\chi^2$ samples retained for each dataset.}
    \label{fig:mass_coupling_posterior}
\end{figure}

\begin{table*}[t]
\makeatletter
\let\@arstrut\@arstrut@org
\makeatother
\caption{Marginalized means and equal-tailed $1\sigma$ intervals
for the LRF model on \dataset{1}, \dataset{2}, and \dataset{3}.}
\label{tab:posterior_means}
\centering
\small
\begin{tabular}{@{}lccc@{}}
\toprule
Parameter & \dataset{1} & \dataset{2} & \dataset{3} \\
\midrule
$100\theta_s$ & \postDoneLightTheta & \postDtwoSLightTheta & \postDthreeLLightTheta \\
$\omega_b$ & \postDoneLightBaryon & \postDtwoSLightBaryon & \postDthreeLLightBaryon \\
$\omega_{\chi,0}$ & \postDoneLightDarkMatterTodayComb & \postDtwoSLightDarkMatterTodayComb & \postDthreeLLightDarkMatterTodayComb \\
$\ln(10^{10}A_s)$ & \postDoneLightLogA & \postDtwoSLightLogA & \postDthreeLLightLogA \\
$n_s$ & \postDoneLightTilt & \postDtwoSLightTilt & \postDthreeLLightTilt \\
$\tau_{\rm reio}$ & \postDoneLightTau & \postDtwoSLightTau & \postDthreeLLightTau \\
\addlinespace
$10^3\beta$ & \postDoneLightBetaScaled & \postDtwoSLightBetaScaled & \postDthreeLLightBetaScaled \\
$m_\phi/H_0$ & \postDoneLightMass & \postDtwoSLightMass & \postDthreeLLightMass \\
\addlinespace
$H_0$ [km\,s$^{-1}$\,Mpc$^{-1}$] & \postDoneLightHubble & \postDtwoSLightHubble & \postDthreeLLightHubble \\
$\sigma_8$ & \postDoneLightSigmaEightComb & \postDtwoSLightSigmaEightComb & \postDthreeLLightSigmaEightComb \\
$S_8$ & \postDoneLightSeightComb & \postDtwoSLightSeightComb & \postDthreeLLightSeightComb \\
\bottomrule
\end{tabular}
\end{table*}

\textit{Posterior distributions.} 
The marginalized constraints on the LRF parameters (means and $68\%$ confidence regions) for \dataset{1}--\dataset{3} are given in Table~\ref{tab:posterior_means}.
Figure~\ref{fig:mass_coupling_posterior} shows the joint posterior of the scalar mass and coupling for \dataset{2} and \dataset{3}. While CMB and BAO data alone allow a relatively broad range of scalar masses, the addition of Pantheon+ and CMB lensing considerably narrows this range, from $m_\phi/H_0=\postDtwoSLightMass$ to $m_\phi/H_0=\postDthreeLLightMass$. The corresponding constraints on the coupling change comparatively little. This is consistent with the sensitivity of the SN data to the time at which the dark matter mass turns around and begins to increase. Some further parameter constraints and correlations are shown in Figs.~\ref{fig:posterior_triangle_light} and~\ref{fig:posterior_triangle_models} in the appendix.

\section{Conclusions} \label{sec:conclusion}

We have shown that a simple renormalizable model of a long-range force between dark matter particles can account for the apparent evolution of dark energy favored by current cosmological data. With only two additional parameters, the model fits CMB, BAO, and SN data at a level comparable to that achieved with the phenomenological $w_0w_a$ parametrization, matching its improvement over $\Lambda$CDM for the Pantheon+ dataset. The data favor a scalar mass $m_\phi\simeq2H_0$ and a force strength $\beta\simeq4\times10^{-3}$, for which the dark matter mass decreases during matter domination before exhibiting a slight increase at late times. The attractive force enhances dark matter clustering, partially compensating for the effect of the reduced matter density on CMB lensing.

Since the dark force acts only on dark matter, it violates the weak equivalence principle between dark matter and baryons. This may allow independent tests of this scenario. A recent analysis of galactic warps~\cite{Desmond:2026lds} constrains static dark fifth forces at a level in some tension with our preferred couplings. 
Our model, however, also includes a velocity-dependent acceleration that this analysis does not capture, so the bound is not directly applicable.
A complementary test of this framework could come from dark-matter-dominated satellite galaxies, particularly the ultra-faint dwarfs of the Milky Way. In the external field of the host galaxy, the differential acceleration of stars and dark matter can offset the stellar component from the center of its halo and produce an asymmetry between the leading and trailing tidal tails~\cite{Kesden:2006zb,Kesden:2006vz,Keselman:2009oaz}. We leave a dedicated study of the current bounds and projected reach of these complementary probes for future work.

Our results show that a long-range force between dark matter particles can account for the apparent evolution of dark energy, including the crossing of the phantom divide. In the near future, improved BAO and SN measurements will test the predicted evolution of the dark matter mass, while full-shape analyses of the galaxy power spectrum will further probe this scenario~\cite{Archidiacono:2022iuu,Bottaro:2023wkd,Bottaro:2024pcb}. Together with the astrophysical tests discussed above, these observations will determine whether the apparent evolution of dark energy is in fact the first sign of new interactions in the dark sector.

\section*{Acknowledgments}
The authors thank Kyle Dawson, Zheng Zheng, Hongwan Liu, Huangyu Xiao, and Xucheng Gan for useful discussions and feedback.
TY is supported by the Gravity, Spacetime, and Particle Physics (GRASP) Initiative from Harvard University and the Samsung Science and Technology Foundation under Project No.~SSTF-BA2201-06. ZC and SM are supported by the National Science Foundation under grant number PHY-2514660 and by the Maryland Center for Fundamental Physics. GMT is partially supported by the  National Science Foundation under grant Number PHY-2412828.\\

\noindent\textbf{AI Disclosure:} We acknowledge the use of OpenAI’s models (GPT-5.6 Sol, GPT-6.1 Sol, GPT-6.2 Sol, and GPT-6.3 Astra) and Anthropic’s models (Claude Fable 5, Claude Fable 5.1, Claude Opus 5, and Claude Opus 5.5) for assistance in developing numerical codes, polishing the manuscript, and identifying typographical and grammatical errors. All analytic calculations and results have been independently done by the authors.

\clearpage
\appendix
\setcounter{secnumdepth}{2}
\section{Numerical results} \label{app:numerical}

\subsection*{Fits to the original supernova samples}

To compare with previous analyses, we repeat the fits with the original Union3~\cite{Rubin:2023jdq} and DES Year~5~\cite{DES:2024jxu} samples in place of Union3.1 and DES-Dovekie, respectively, keeping the CMB and BAO data fixed. We denote these combinations by \originalDataset{4} and \originalDataset{5}. Tables~\ref{tab:components_original} and~\ref{tab:fits_original} give the individual likelihood contributions and best-fit parameters.

Both original samples prefer a large deviation from $\Lambda$CDM. For the LRF model, we get $\Delta\chi^2=\dchiDfourLLight$ and $\dchiDfiveLLight$ for \originalDataset{4} and \originalDataset{5}, respectively, compared to $\dchiDfourRLight$ and $\dchiDfiveRLight$ for the revised datasets. The improvement of $w_0w_a$ over \lcdm increases by a similar amount and thus the relative improvement of the two models does not change significantly. The earlier samples prefer a slightly heavier mediator, $m_\phi\simeq2.3H_0$, and a relatively stronger force, $\beta\simeq(4.5$--$5.3)\times10^{-3}$.

\onecolumngrid
\vspace{10mm}
\noindent\begin{minipage}{\textwidth}
\makeatletter
\let\@arstrut\@arstrut@org
\makeatother
\captionof{table}{Best-fit values of $\chi^2$ for the original Union3
(\originalDataset{4}) and DES Year~5 (\originalDataset{5}) samples.
Each $\Delta\chi^2$ is relative to $\Lambda$CDM for the same dataset.
The totals use unrounded contributions and include the Planck calibration term.}
\label{tab:components_original}
\centering
\footnotesize
\setlength{\tabcolsep}{3.5pt}
\begin{tabular}{@{}ll*{10}{r}@{}}
\toprule
 & & & & \multicolumn{8}{c}{Likelihood contributions to $\chi^2$} \\
\cmidrule(lr){5-12}
Dataset & Model & $\chi^2_{\rm tot}$ & $\Delta\chi^2$ & ACT & Planck cut
        & Low-$\ell$ TT & Low-$\ell$ EE & ACT lens. & PR4 lens. & DESI DR2 & SN \\
\midrule
\originalDataset{4} & $\Lambda$CDM & \fitDfourLLCDMChi & \textemdash{} & \fitDfourLLCDMChiAct & \fitDfourLLCDMChiPlanckCut & \fitDfourLLCDMChiLowTT & \fitDfourLLCDMChiLowEE & \fitDfourLLCDMChiActLens & \fitDfourLLCDMChiPlanckLens & \fitDfourLLCDMChiBao & \fitDfourLLCDMChiSn \\
 & LRF & \fitDfourLLightChi & \dchiDfourLLight & \fitDfourLLightChiAct & \fitDfourLLightChiPlanckCut & \fitDfourLLightChiLowTT & \fitDfourLLightChiLowEE & \fitDfourLLightChiActLens & \fitDfourLLightChiPlanckLens & \fitDfourLLightChiBao & \fitDfourLLightChiSn \\
 & $w_0w_a$ & \fitDfourLWowaChi & \dchiDfourLWowa & \fitDfourLWowaChiAct & \fitDfourLWowaChiPlanckCut & \fitDfourLWowaChiLowTT & \fitDfourLWowaChiLowEE & \fitDfourLWowaChiActLens & \fitDfourLWowaChiPlanckLens & \fitDfourLWowaChiBao & \fitDfourLWowaChiSn \\
 & \lrfMassless & \fitDfourLMasslessChi & \dchiDfourLMassless
 & \fitDfourLMasslessChiAct & \fitDfourLMasslessChiPlanckCut & \fitDfourLMasslessChiLowTT & \fitDfourLMasslessChiLowEE
 & \fitDfourLMasslessChiActLens & \fitDfourLMasslessChiPlanckLens & \fitDfourLMasslessChiBao & \fitDfourLMasslessChiSn \\
 & \uncoupledQuintessence & \fitDfourLUncoupledChi & \dchiDfourLUncoupled
 & \fitDfourLUncoupledChiAct & \fitDfourLUncoupledChiPlanckCut & \fitDfourLUncoupledChiLowTT & \fitDfourLUncoupledChiLowEE
 & \fitDfourLUncoupledChiActLens & \fitDfourLUncoupledChiPlanckLens & \fitDfourLUncoupledChiBao & \fitDfourLUncoupledChiSn \\
\midrule
\originalDataset{5} & $\Lambda$CDM & \fitDfiveLLCDMChi & \textemdash{} & \fitDfiveLLCDMChiAct & \fitDfiveLLCDMChiPlanckCut & \fitDfiveLLCDMChiLowTT & \fitDfiveLLCDMChiLowEE & \fitDfiveLLCDMChiActLens & \fitDfiveLLCDMChiPlanckLens & \fitDfiveLLCDMChiBao & \fitDfiveLLCDMChiSn \\
 & LRF & \fitDfiveLLightChi & \dchiDfiveLLight & \fitDfiveLLightChiAct & \fitDfiveLLightChiPlanckCut & \fitDfiveLLightChiLowTT & \fitDfiveLLightChiLowEE & \fitDfiveLLightChiActLens & \fitDfiveLLightChiPlanckLens & \fitDfiveLLightChiBao & \fitDfiveLLightChiSn \\
 & $w_0w_a$ & \fitDfiveLWowaChi & \dchiDfiveLWowa & \fitDfiveLWowaChiAct & \fitDfiveLWowaChiPlanckCut & \fitDfiveLWowaChiLowTT & \fitDfiveLWowaChiLowEE & \fitDfiveLWowaChiActLens & \fitDfiveLWowaChiPlanckLens & \fitDfiveLWowaChiBao & \fitDfiveLWowaChiSn \\
 & \lrfMassless & \fitDfiveLMasslessChi & \dchiDfiveLMassless
 & \fitDfiveLMasslessChiAct & \fitDfiveLMasslessChiPlanckCut & \fitDfiveLMasslessChiLowTT & \fitDfiveLMasslessChiLowEE
 & \fitDfiveLMasslessChiActLens & \fitDfiveLMasslessChiPlanckLens & \fitDfiveLMasslessChiBao & \fitDfiveLMasslessChiSn \\
 & \uncoupledQuintessence & \fitDfiveLUncoupledChi & \dchiDfiveLUncoupled
 & \fitDfiveLUncoupledChiAct & \fitDfiveLUncoupledChiPlanckCut & \fitDfiveLUncoupledChiLowTT & \fitDfiveLUncoupledChiLowEE
 & \fitDfiveLUncoupledChiActLens & \fitDfiveLUncoupledChiPlanckLens & \fitDfiveLUncoupledChiBao & \fitDfiveLUncoupledChiSn \\
\bottomrule
\end{tabular}
\end{minipage}
\par\bigskip
\noindent\begin{minipage}{\textwidth}
\makeatletter
\let\@arstrut\@arstrut@org
\makeatother
\captionof{table}{Best-fit parameters for the original Union3
(\originalDataset{4}) and DES Year~5 (\originalDataset{5}) samples.}
\label{tab:fits_original}
\centering
\small
\setlength{\tabcolsep}{4pt}
\begin{tabular}{@{}l*{10}{r}@{}}
\toprule
 & \multicolumn{5}{c}{\originalDataset{4} (Union3)} & \multicolumn{5}{c}{\originalDataset{5} (DES Year 5)} \\
\cmidrule(lr){2-6}\cmidrule(lr){7-11}
Parameter
 & $\Lambda$CDM & LRF & $w_0w_a$ & \lrfMassless & \uncoupledQuintessence
 & $\Lambda$CDM & LRF & $w_0w_a$ & \lrfMassless & \uncoupledQuintessence \\
\midrule
$100\theta_s$
 & \fitDfourLLCDMTheta & \fitDfourLLightTheta & \fitDfourLWowaTheta & \fitDfourLMasslessTheta & \fitDfourLUncoupledTheta
 & \fitDfiveLLCDMTheta & \fitDfiveLLightTheta & \fitDfiveLWowaTheta & \fitDfiveLMasslessTheta & \fitDfiveLUncoupledTheta \\
$\omega_b$
 & \fitDfourLLCDMBaryon & \fitDfourLLightBaryon & \fitDfourLWowaBaryon & \fitDfourLMasslessBaryon & \fitDfourLUncoupledBaryon
 & \fitDfiveLLCDMBaryon & \fitDfiveLLightBaryon & \fitDfiveLWowaBaryon & \fitDfiveLMasslessBaryon & \fitDfiveLUncoupledBaryon \\
$\omega_{\chi,0}$
 & \fitDfourLLCDMDarkMatter & \fitDfourLLightDarkMatterToday & \fitDfourLWowaDarkMatter & \fitDfourLMasslessDarkMatterToday & \fitDfourLUncoupledDarkMatter
 & \fitDfiveLLCDMDarkMatter & \fitDfiveLLightDarkMatterToday & \fitDfiveLWowaDarkMatter & \fitDfiveLMasslessDarkMatterToday & \fitDfiveLUncoupledDarkMatter \\
$\ln(10^{10}A_s)$
 & \fitDfourLLCDMLogA & \fitDfourLLightLogA & \fitDfourLWowaLogA & \fitDfourLMasslessLogA & \fitDfourLUncoupledLogA
 & \fitDfiveLLCDMLogA & \fitDfiveLLightLogA & \fitDfiveLWowaLogA & \fitDfiveLMasslessLogA & \fitDfiveLUncoupledLogA \\
$n_s$
 & \fitDfourLLCDMTilt & \fitDfourLLightTilt & \fitDfourLWowaTilt & \fitDfourLMasslessTilt & \fitDfourLUncoupledTilt
 & \fitDfiveLLCDMTilt & \fitDfiveLLightTilt & \fitDfiveLWowaTilt & \fitDfiveLMasslessTilt & \fitDfiveLUncoupledTilt \\
$\tau_{\rm reio}$
 & \fitDfourLLCDMTau & \fitDfourLLightTau & \fitDfourLWowaTau & \fitDfourLMasslessTau & \fitDfourLUncoupledTau
 & \fitDfiveLLCDMTau & \fitDfiveLLightTau & \fitDfiveLWowaTau & \fitDfiveLMasslessTau & \fitDfiveLUncoupledTau \\
\addlinespace
$10^3\beta$
 & \textemdash{} & \fitDfourLLightBetaScaled & \textemdash{} & \fitDfourLMasslessBetaScaled & \fitUncoupledBetaScaled
 & \textemdash{} & \fitDfiveLLightBetaScaled & \textemdash{} & \fitDfiveLMasslessBetaScaled & \fitUncoupledBetaScaled \\
$m_\phi/H_0$
 & \textemdash{} & \fitDfourLLightMass & \textemdash{} & \fitMasslessMass & \fitDfourLUncoupledMass
 & \textemdash{} & \fitDfiveLLightMass & \textemdash{} & \fitMasslessMass & \fitDfiveLUncoupledMass \\
$\phi_i/M_{\rm Pl}$
 & \textemdash{} & \textemdash{} & \textemdash{} & \textemdash{} & \fitDfourLUncoupledPhiIni
 & \textemdash{} & \textemdash{} & \textemdash{} & \textemdash{} & \fitDfiveLUncoupledPhiIni \\
$w_0$
 & \textemdash{} & \textemdash{} & \fitDfourLWowaWzero & \textemdash{} & \textemdash{}
 & \textemdash{} & \textemdash{} & \fitDfiveLWowaWzero & \textemdash{} & \textemdash{} \\
$w_a$
 & \textemdash{} & \textemdash{} & \fitDfourLWowaWa & \textemdash{} & \textemdash{}
 & \textemdash{} & \textemdash{} & \fitDfiveLWowaWa & \textemdash{} & \textemdash{} \\
\addlinespace
$H_0$ [km\,s$^{-1}$\,Mpc$^{-1}$]
 & \fitDfourLLCDMHubble & \fitDfourLLightHubble & \fitDfourLWowaHubble & \fitDfourLMasslessHubble & \fitDfourLUncoupledHubble
 & \fitDfiveLLCDMHubble & \fitDfiveLLightHubble & \fitDfiveLWowaHubble & \fitDfiveLMasslessHubble & \fitDfiveLUncoupledHubble \\
$\sigma_8$
 & \fitDfourLLCDMSigmaEightComb & \fitDfourLLightSigmaEightComb & \fitDfourLWowaSigmaEightComb & \fitDfourLMasslessSigmaEightComb & \fitDfourLUncoupledSigmaEight
 & \fitDfiveLLCDMSigmaEightComb & \fitDfiveLLightSigmaEightComb & \fitDfiveLWowaSigmaEightComb & \fitDfiveLMasslessSigmaEightComb & \fitDfiveLUncoupledSigmaEight \\
$S_8$
 & \fitDfourLLCDMSeightComb & \fitDfourLLightSeightComb & \fitDfourLWowaSeightComb & \fitDfourLMasslessSeightComb & \fitDfourLUncoupledSeight
 & \fitDfiveLLCDMSeightComb & \fitDfiveLLightSeightComb & \fitDfiveLWowaSeightComb & \fitDfiveLMasslessSeightComb & \fitDfiveLUncoupledSeight \\
\bottomrule
\end{tabular}
\end{minipage}
\clearpage
\twocolumngrid

\subsection*{Posterior distributions} \label{app:posteriors}

Fig.~\ref{fig:posterior_triangle_light} shows the posterior distributions of the cosmological and dark-sector parameters of the LRF model for \dataset{1}--\dataset{3}, together with the derived quantities $H_0$, $\sigma_8$, and $S_8$. As in the main text, the LRF posteriors are conditional on $\beta>10^{-3}$ and $m_\phi/H_0<\lightPosteriorMassMax$. The scalar mass is more tightly constrained by \dataset{3}, while the constraints on the coupling vary relatively little between the three data combinations (Table~\ref{tab:posterior_means}).

\onecolumngrid
\vfill
\noindent\begin{minipage}{\textwidth}
\centering
\includegraphics[width=\linewidth,height=0.95\textheight,keepaspectratio]{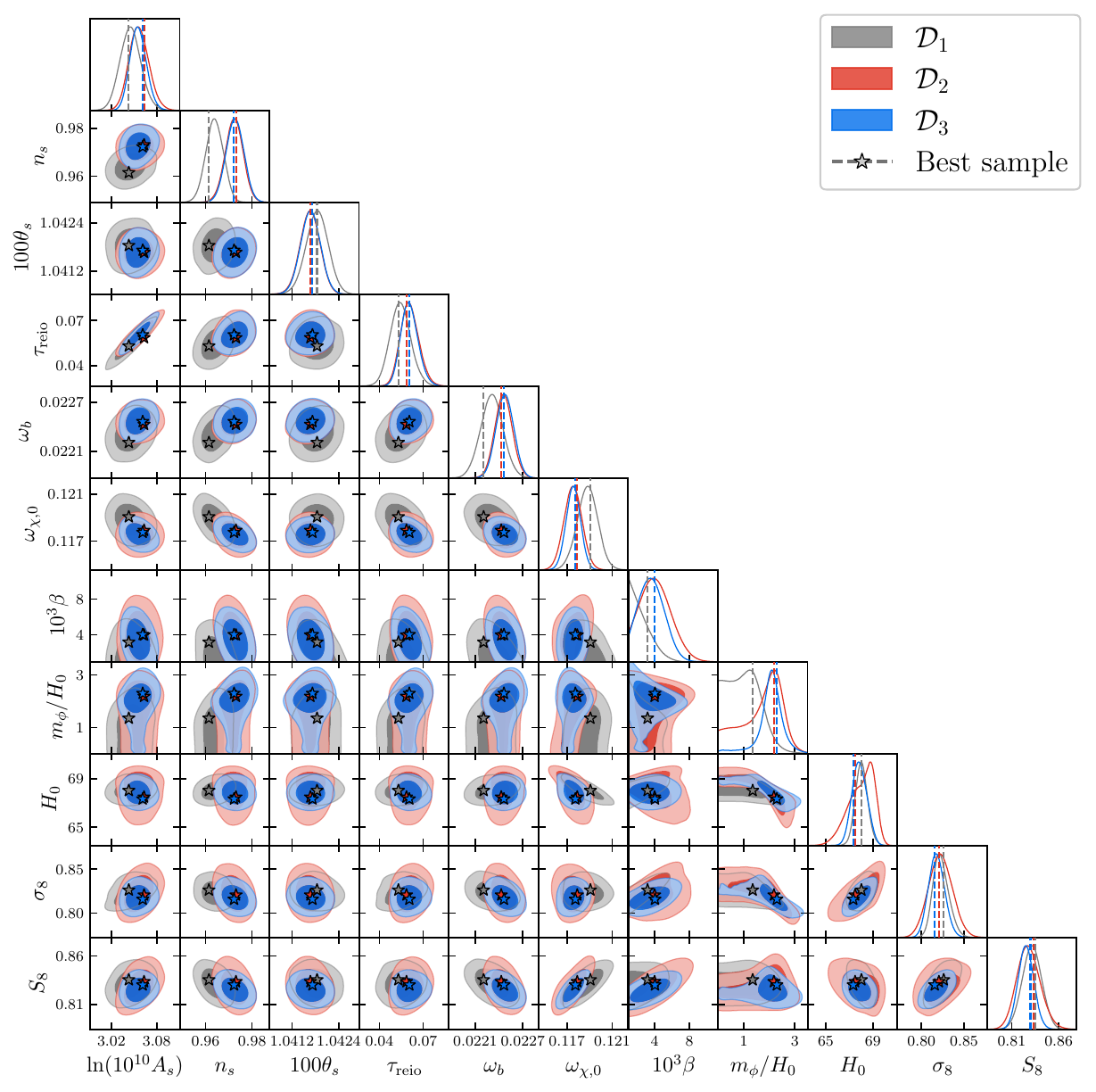}
\captionof{figure}{LRF posteriors for \dataset{1} (gray),
\dataset{2} (red), and \dataset{3} (blue). Diagonal panels show the
one-dimensional marginalized densities. The filled contours enclose
\posteriorInnerLevel\ and \posteriorOuterLevel\ of the marginalized densities.}
\label{fig:posterior_triangle_light}
\end{minipage}
\clearpage
\twocolumngrid

Fig.~\ref{fig:posterior_triangle_models} compares the posterior distributions of the cosmological parameters common to the LRF, $w_0w_a$, and $\Lambda$CDM models for \dataset{3}. In both figures, dashed lines and stars mark the sample with the lowest $\chi^2$ in each posterior.

\onecolumngrid
\vfill
\noindent\begin{minipage}{\textwidth}
\centering
\includegraphics[width=\linewidth,height=0.90\textheight,keepaspectratio]{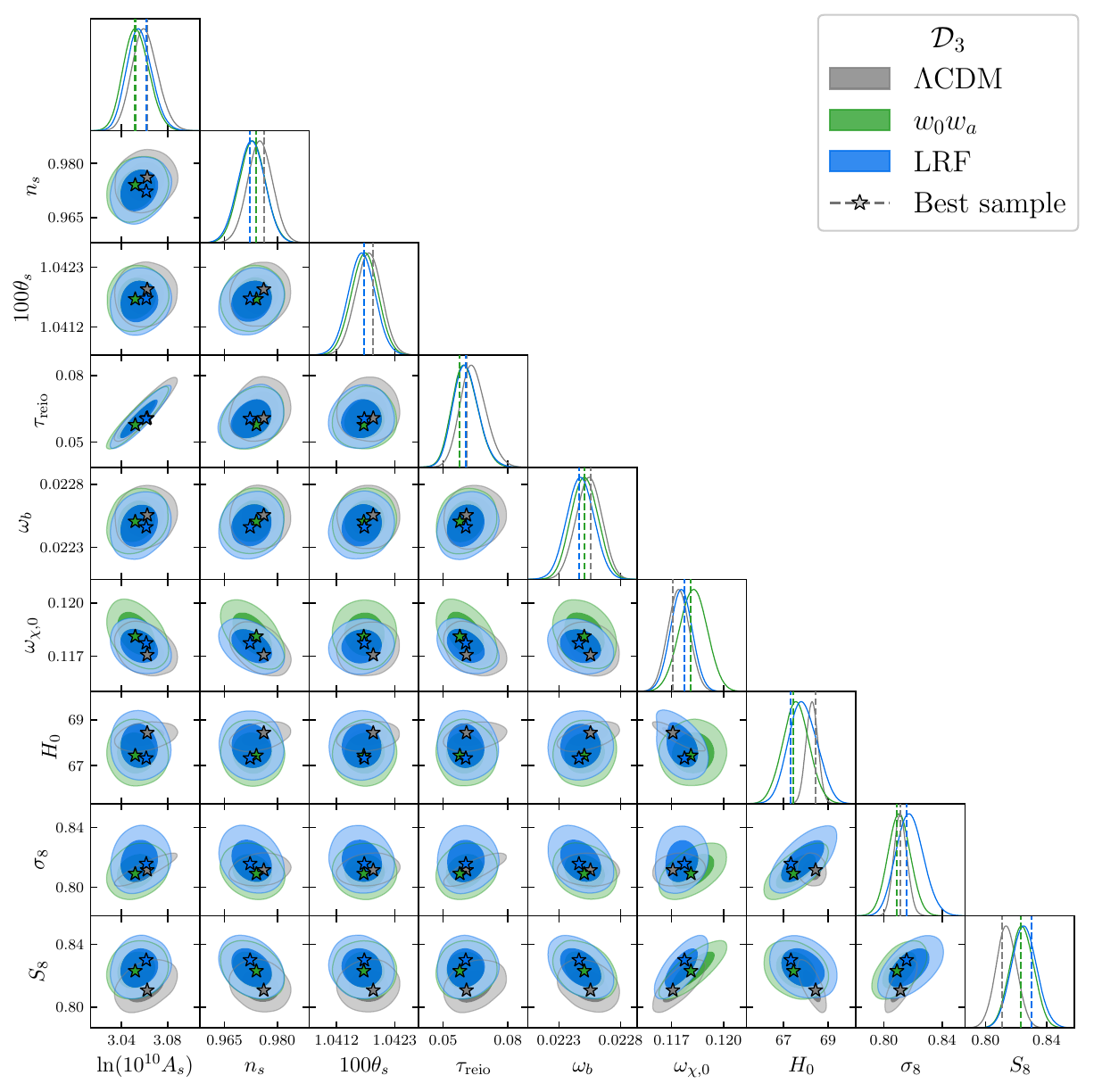}
\captionof{figure}{Comparison of the LRF model (blue) with
$w_0w_a$ (green) and $\Lambda$CDM (gray) on \dataset{3}.
The contours enclose
\posteriorInnerLevel\ and \posteriorOuterLevel\ of the marginalized density.}
\label{fig:posterior_triangle_models}
\end{minipage}
\clearpage
\twocolumngrid

\clearpage
\bibliography{bibtex}
\end{document}